\documentclass[11pt]{article}
\usepackage[margin=1in]{geometry}
\usepackage{amsmath,amssymb,amsthm,mathtools}
\usepackage{xcolor}
\usepackage{graphicx}
\usepackage{tikz}
\graphicspath{{figs_newconv/}{./}{Simulations/}}
\usepackage[colorlinks=true,allcolors=blue]{hyperref}

\newcommand{\ket}[1]{\lvert #1\rangle}
\newcommand{\bra}[1]{\langle #1\rvert}
\newcommand{\ip}[2]{\langle #1 | #2 \rangle}
\newcommand{\proj}[1]{\lvert #1\rangle\!\langle #1\rvert}
\newcommand{\dyad}[2]{\lvert #1\rangle\!\langle #2\rvert}
\newcommand{\hc}{\mathrm{h.c.}}
\DeclareMathOperator{\Tr}{Tr}
\DeclareMathOperator{\Sym}{Sym}
\DeclareMathOperator{\lcm}{lcm}
\newcommand{\C}{\mathbb{C}}
\newcommand{\N}{\mathbb{N}}
\newcommand{\Z}{\mathbb{Z}}
\newcommand{\zb}{\ket{\bar0}}
\newcommand{\ob}{\ket{\bar1}}

\newcommand{\jarg}[1]{#1}

\theoremstyle{plain}
\newtheorem{theorem}{Theorem}[subsection]
\makeatletter\@addtoreset{theorem}{section}\makeatother
\newtheorem{lemma}[theorem]{Lemma}
\newtheorem{corollary}[theorem]{Corollary}
\newtheorem{proposition}[theorem]{Proposition}
\theoremstyle{definition}
\newtheorem{definition}[theorem]{Definition}
\newtheorem{remark}[theorem]{Remark}

\title{Perfect Secrecy under Quantum Key Reuse:\\ Copy Thresholds, Onset, and Noise%
\thanks{U.S. patent application No.~19/859,488, filed 2 November 2026.}}
\author{Michael Ilan\textsuperscript{$\dagger,\ddagger$}
  \and Nir Sharon\textsuperscript{$\dagger,\S$}
  \and Ira Wolfson\textsuperscript{$\dagger,\P$}}
\date{}

\begin{document}
\maketitle
\begingroup\centering\small
$\dagger$\,Quantum X Labs Ltd., Tel Aviv, Israel.\qquad $\ddagger$\,The Rachel and Selim Benin School of Computer Science and Engineering, The Hebrew University of Jerusalem, Jerusalem, Israel.\par
$\S$\,School of Mathematical Sciences, Tel Aviv University, Tel Aviv, Israel.\qquad $\P$\,Department of Electrical Engineering, Braude College of Engineering, Karmiel, Israel.\par
\endgroup
\medskip

\begin{abstract}
The \jarg{one-time pad} is unconditionally secure but cannot be reused. For quantum messages a
sharper reuse question arises, one key encrypting many identical copies at once, and it is
generically unsafe, since copies can leak what a single copy hides. We show that this reuse
nonetheless has an exact, unconditionally secure regime, and we determine its entire boundary. When
one phase key drawn from $K$ cyclic settings encrypts $t$ identical copies of a phase message carried
on $g$ qubits, the states of all messages coincide below a sharp threshold at $d_0=K/\gcd(K,g)$
copies: the \jarg{accessible information} is exactly zero, and a key may be reused on up to
$t_{\max}=d_0-1$ copies with nothing an unbounded adversary can extract. At the threshold the first
leak is a \jarg{heralded} event of probability $2^{1-d_0}$, carrying the message in a \jarg{GHZ
coherence}, and a closed form gives the optimal distinguishing advantage at every copy beyond. No
phase key hides $t$ copies with fewer than $t+1$ settings or less than $\log_2(t+1)$ bits, and only
the regular polygon attains both, so the uniform cyclic key with $\gcd(K,g)=1$ is optimal; its cost
is linear in $t$, against at least $(t+1)^2$ unitaries for arbitrary qubit states. The guarantee is
stable under noise: no operation after the key, and no key-covariant operation before it, can create
leakage, and under local \jarg{dephasing} the eavesdropper's \jarg{onset} leak falls as $\eta^{d_0}$
while the receiver's signal falls only as $\eta$. We locate the edges of the guarantee, a
known-reference leak and the pure-phase requirement, and observe the \jarg{heralded} \jarg{onset}, and
the null below the threshold, on superconducting hardware and under a trapped-ion noise model. The
results give the exact operating envelope for information-theoretically secure key reuse on a quantum
channel.
\end{abstract}

\section{Introduction}\label{sec:intro}

A \jarg{private quantum channel} hides a message by conjugating it with a secret random unitary: if the \jarg{key ensemble} $\{p_k,U_k\}$ maps every message to one fixed state, an eavesdropper without the key learns nothing~\cite{mosca2000,ambainis2000,boykin2003,leung2002}. Hiding an arbitrary qubit this way costs four \jarg{Pauli keys} (the quantum one-time pad); restricting the \jarg{source} lowers the price~\cite{boudaziman2007,leejeong2021}. A basic question for any such channel is \jarg{key reuse}: what happens when one secret key encrypts $t$ identical copies of a message at once~\cite{damgard2005,fehrsalvail2017}? This is not a contrived abuse but the generic photonic situation, where a ``single-photon'' pulse is a \jarg{weak coherent state} of several photons in one mode, turned together by a single polarization element~\cite{bsz2020,cao2015}. Reuse is known to be dangerous: Bouda and Bu\v{z}ek showed that identical \jarg{ciphertexts} can leak even when each copy alone is perfectly randomized, and concluded that repeated copies need independent keys~\cite{boudabuzek2003}. The closest work treats the \jarg{universal source}. Bouda, Sedl\'ak and Ziman consider \jarg{Haar-random} and \jarg{$k$-design} keys for multi-photon pulses~\cite{bsz2020}, and Broadbent, Gonz\'alez-Guill\'en and Schuknecht study this very reuse as the \jarg{broadcast} of one message to $t$ recipients~\cite{bgs2022}: they show that one quantum one-time-pad key used on two copies leaks, build schemes for $t$ copies from symmetric unitary $t$-designs, and show that such a design needs at least $(\dim\Sym^t)^2$ unitaries, $(t+1)^2$ for a qubit~\cite[Lemma~6.4]{bgs2022}. We restrict the source instead: for phase messages, $t+1$ key settings suffice. For the phase-restricted source the operative mechanism is the \jarg{charge superselection} familiar from \jarg{discrete phase randomization} in \jarg{quantum key distribution}: averaging a message over $K$ equally spaced phases annihilates every \jarg{coherence} whose \jarg{charge} is not a multiple of $K$~\cite{cao2015}.

We turn this cancellation into an exact security theory of key reuse: reuse is not simply dangerous but has a sharp, unconditionally secure regime whose entire boundary we determine. For the \jarg{cyclic phase code} there is an exact \jarg{copy threshold} $t_{\max}=K/\gcd(K,g)-1$ below which the \jarg{ciphertexts} of all messages coincide and the \jarg{accessible information} is exactly zero---the hiding is \jarg{information-theoretic}, and a key is safe to reuse on up to $t_{\max}$ copies with nothing an unbounded eavesdropper can extract (Corollary~\ref{cor:holevo}). We then map what lies past the boundary and how robust it is: the leakage at \jarg{onset} and at every copy beyond in closed form, with the \jarg{optimal attack} that saturates it; the \jarg{heralded}, exponentially faint structure of the first leak; the minimality of the uniform cyclic key, at a key cost linear rather than quadratic in $t$; and the behaviour under repetition and noise, where no admissible channel can manufacture leakage and \jarg{dephasing} suppresses the eavesdropper exponentially faster than the receiver. The phase-randomization rule supplies only the bare fact that the \jarg{ciphertexts} are identical in some range; what we establish is the exact extent of that range, the graded failure beyond it, the optimal adversary, and the noise robustness---the complete operating envelope a secure channel is built from. We fix the envelope's edges (a known-reference leak, the pure-phase requirement) precisely, and measure the \jarg{heralded} \jarg{onset}, and the null below threshold, on a superconducting processor, with a trapped-ion worst-case noise model as a stress test. Throughout, the currency is the \jarg{Helstrom bound}~\cite{helstrom1976}: the optimal chance of telling two equally likely \jarg{ciphertexts} apart is $\tfrac12(1+\Delta)$ with $\Delta$ the \jarg{trace distance}, so $\Delta$ \emph{is} the leakage, already optimized over every measurement.

\section{Definitions}

We first fix the objects the results are about: what is sent, how it is encrypted, and how leakage
is measured. Throughout, the secret is a phase, and everything turns on how a key-dependent phase
acts on states with different numbers of ones.

\begin{definition}[Message, \jarg{carrier}, \jarg{charge}]\label{def:code}
The secret is a phase $\phi\in[0,2\pi)$. A \emph{\jarg{carrier}} is $g$ qubits, $g\in\N$; its two ends are
$\zb=\ket0^{\otimes g}$ and $\ob=\ket1^{\otimes g}$. The message is the phase between the ends:
\[
  \ket{\psi_{g,\phi}}=\tfrac{1}{\sqrt2}\big(\zb+e^{i\phi}\ob\big)\in(\C^2)^{\otimes g}.
\]
The \emph{\jarg{charge}} of a basis string is its number of ones. The \jarg{carrier}'s ends have \jarg{charge} $0$ and $g$,
so $g$ is both the number of qubits and the \jarg{charge} gap of the \jarg{coherence} $\dyad{\bar0}{\bar1}$.
\end{definition}

A \jarg{carrier} is usually prepared by a Hadamard gate on its first qubit, a chain of CNOT gates from that
qubit to the other $g-1$, and a phase gate $\proj0+e^{i\phi}\proj1$ on any one qubit. The simplest
\jarg{carrier} is a single qubit, $(\ket0+e^{i\phi}\ket1)/\sqrt2$, with \jarg{charge} gap $1$; a two-qubit \jarg{carrier},
$(\ket{00}+e^{i\phi}\ket{11})/\sqrt2$, has \jarg{charge} gap $2$. In general the \jarg{charge} gap is the number of
qubits in the \jarg{carrier}, and it is the only property of the \jarg{carrier} that the key can see.

\begin{definition}[\jarg{Alphabet}]\label{def:alphabet}
A finite set $\mathcal A\subset[0,2\pi)$, $m=\lvert\mathcal A\rvert$; uniform choice
$\{2\pi\ell/m\}_{\ell=0}^{m-1}$.
\end{definition}

In use, the sender does not pick an arbitrary phase but one from a fixed \jarg{alphabet} known to both
parties. It is tempting to think that $g$ is somehow connected to the \jarg{alphabet}. It is not: $\phi$
sits once, on $\ob$, so an \jarg{alphabet} is just a set of points on the circle, and the same \jarg{alphabet}
can be used with \jarg{carriers} of any size.

The sender hides the phase with a secret, key-dependent rotation of every qubit.

\begin{definition}[Key, reuse]\label{def:key}
Fix $K\ge2$ and let $\zeta=e^{2\pi i/K}$. The key is a secret index $a\in\{0,\dots,K-1\}$, drawn
uniformly at random. Key $a$ rotates each qubit by $V_a=\proj0+\zeta^a\proj1$. Since $V_a$
multiplies $\ket1$ by $\zeta^a$, it multiplies a basis string with $n$ ones by $\zeta^{an}$; on a
\jarg{carrier} it leaves $\zb$ unchanged and multiplies $\ob$ by $\zeta^{ag}$. \emph{Reuse} means that one
drawn key is applied to every qubit of every copy.
\end{definition}

On hardware, $V_a$ is a single-qubit phase gate by the angle $2\pi a/K$, applied to every qubit. Its
net effect on a \jarg{carrier} is to add $2\pi ag/K$ to the secret. The key therefore acts on the message
only through $ag \bmod K$, and when $g$ and $K$ share a factor, fewer distinct shifts occur than
there are keys (Lemma~\ref{lem:effkey}).

The threat is reuse: the same key protects several copies of the same message.

\begin{definition}[Copies, rungs]\label{def:copies}
$t\ge1$ identical \jarg{carriers} ($tg$ qubits) under one key. \emph{Rung} $r$: exactly $r$ \jarg{carriers} at $\ob$,
the rest at $\zb$; it has $n_r=rg$ ones. $\ket{D_r^t}$ is the normalized symmetric sum over the
$\binom tr$ choices of those \jarg{carriers} (a \jarg{Dicke state} over \jarg{carriers}); $P_r=\proj{D_r^t}$;
$W_t=\mathrm{span}\{\ket{D_r^t}\}_{r=0}^t$.
\end{definition}

For example, with $t=2$ \jarg{carriers}, rung $1$ is $\ket{D_1^2}=(\ket{\bar1\,\bar0}+\ket{\bar0\,\bar1})/\sqrt2$.
Rungs are the natural unit because the key cannot tell apart the configurations within a rung: all
of them have $rg$ ones.

\begin{remark}[The working space $W_t$]\label{rem:Wt}
$W_t$ has dimension $t+1$, inside the $2^{tg}$-dimensional space of the $tg$ qubits. Every
$t$-copy message state lies in it (Lemma~\ref{lem:ladder}). Each key acts on it diagonally:
$\ket{D_r^t}$ is a sum of strings with $rg$ ones, so $V_a^{\otimes tg}\ket{D_r^t}=\zeta^{arg}\ket{D_r^t}$
(Definition~\ref{def:key}). Hence every $\sigma_t(\phi)$ is supported on $W_t$, and every \jarg{trace
distance} and optimal measurement below is computed there, on $(t+1)\times(t+1)$ matrices.
$P_r$ projects onto the one vector $\ket{D_r^t}$, not onto all strings with $rg$ ones, so
$V_a^{\otimes tg}=\sum_r\zeta^{an_r}P_r$ holds on $W_t$ only.
\end{remark}

An eavesdropper who intercepts the $t$ copies does not know $a$, so the state she holds is the
average over keys. We first define the averaging operation, then the channel it realizes.

\begin{definition}[\jarg{Twirl}]\label{def:twirl}
The \emph{\jarg{twirl}} on $t$ copies is the average of the $K$ key rotations:
\[
  \mathcal T_t(X)=\frac1K\sum_{a=0}^{K-1}V_a^{\otimes tg}\,X\,(V_a^\dagger)^{\otimes tg}.
\]
\end{definition}

The \jarg{twirl} is a map on operators. Applied to the transmitted copies, it is the channel through which
the eavesdropper receives them.

\begin{definition}[Channel]\label{def:channel}
When the secret is $\phi$, the eavesdropper receives
\[
  \sigma_t(\phi)=\mathcal T_t\big(\proj{\psi_{g,\phi}}^{\otimes t}\big).
\]
\end{definition}

What the eavesdropper learns is measured by how well she can tell two messages apart.

\begin{definition}[Leakage]\label{def:leakage}
For two messages $\phi,\theta\in\mathcal A$, write $\delta=\phi-\theta$ for their difference;
every leakage formula below depends on the pair only through $\delta$. The \jarg{trace distance} between
two states is
\[
  \Delta(\rho,\sigma)=\tfrac12\lVert\rho-\sigma\rVert_1,
\]
and the \emph{leakage} at $t$ copies is its worst case over the \jarg{alphabet}:
\[
  \varepsilon_t=\sup_{\phi,\theta\in\mathcal A}\Delta\big(\sigma_t(\phi),\sigma_t(\theta)\big).
\]
\end{definition}

The best measurement tells two equally likely states apart with success probability
$\tfrac12(1+\Delta)$. So $\varepsilon_t=0$ means that no measurement on $t$ copies, however elaborate,
does better than guessing between any two messages.

\begin{definition}[Copy threshold]\label{def:threshold}
\[
  t_{\max}=\sup\{t:\varepsilon_t=0\}.
\]
\end{definition}

The copy threshold is the number of times a key can be reused with perfect secrecy.

\begin{definition}[Rung-diagonal state]\label{def:omega}
\[
  \omega_t=2^{-t}\sum_{r=0}^t\tbinom tr\proj{D_r^t}.
\]
\end{definition}

The state $\omega_t$ keeps the rung weights of $t$ copies and drops every \jarg{coherence} between rungs;
it does not depend on $\phi$.

Two integers built from $g$ and $K$ control everything that follows.

\begin{definition}[Threshold integers]\label{def:derived}
\[
  d_0=\frac{K}{\gcd(K,g)},\qquad L=\lcm(K,g)=g\,d_0=n_{d_0}.
\]
$L$ is the \jarg{charge} of the first \jarg{coherence} that survives the \jarg{twirl} ($d_0$ \jarg{carriers} at $\ob$).
If $d_0=1$, set $t_{\max}=0$; otherwise $d_0\ge2$.
\end{definition}

The threshold is therefore set by $d_0$, not by $K$ alone: $t_{\max}=d_0-1$
(Theorem~\ref{thm:threshold}). For a single-qubit \jarg{carrier} $d_0=K$. For a two-qubit \jarg{carrier} and even
$K$, $d_0=K/2$, so the same key protects about half as many copies. Choosing $\gcd(K,g)=1$ always
gives $d_0=K$.

Two departures from the ideal message are studied later: noise on the \jarg{carriers}, and unequal
weights on the two ends.

\begin{definition}[\jarg{Dephasing}]\label{def:dephasing}
\jarg{Dephasing} with strength $\eta$ acts on each \jarg{carrier} by
\[
  \dyad{\bar0}{\bar1}\mapsto\eta\,\dyad{\bar0}{\bar1}.
\]
\end{definition}

\jarg{Dephasing} is usually per qubit: if it multiplies each qubit's \jarg{coherence} by $\lambda$, it multiplies
the \jarg{carrier}'s \jarg{coherence} $\dyad{\bar0}{\bar1}$ by $\lambda^g$. Thus $\eta=\lambda^g$, and larger
\jarg{carriers} lose their \jarg{coherence} faster.

\begin{definition}[Unbalanced message]\label{def:unbalanced}
The message with amplitude $p$ is
\[
  \sqrt p\,\zb+\sqrt{1-p}\,e^{i\phi}\ob .
\]
\end{definition}

The balanced message of Definition~\ref{def:code} is the case $p=\tfrac12$.

\begin{remark}[Three independent integers]\label{rem:threeints}
$g$, $K$, $m$ are independent; only $g,K$ enter $d_0$.
\end{remark}

\section{Charge superselection under the phase twirl}

The key multiplies each basis string by a phase fixed by its \jarg{charge}, so averaging over keys can only
keep or remove \jarg{coherences} between different \jarg{charges}. This section determines which ones survive. We
first write the $t$ copies in the rung basis (Lemma~\ref{lem:ladder}), then evaluate the key average
of a single phase (Lemma~\ref{lem:survival}), and combine the two into a \jarg{selection rule}
(Lemma~\ref{lem:erasure}).

\begin{lemma}[\jarg{Charge} ladder]\label{lem:ladder}
A standard expansion, going back to \jarg{Dicke}'s symmetric states~\cite{dicke1954} and to the atomic
coherent states of Arecchi, Courtens, Gilmore and Thomas~\cite{arecchi1972}, shows that $t$ copies
of a \jarg{carrier} form a single binomial ladder over the rungs:
\[
  \ket{\psi_{g,\phi}}^{\otimes t}=2^{-t/2}\sum_{r=0}^{t}\sqrt{\tbinom tr}\,e^{ir\phi}\ket{D_r^t}.
\]
Rung $r$ enters with amplitude $2^{-t/2}\sqrt{\binom tr}$ and phase $e^{ir\phi}$, and has \jarg{charge}
$n_r=rg$; the \jarg{charges} on the ladder are $0,g,\dots,tg$.
\end{lemma}
\begin{proof}
Expand the product of the $t$ \jarg{carriers}. Each factor contributes either $\zb$ or $e^{i\phi}\ob$, with
weight $1/\sqrt2$. A term with $r$ \jarg{carriers} at $\ob$ carries the phase $e^{ir\phi}$ and has $rg$ ones.
There are $\binom tr$ such terms, and since $\ket{D_r^t}$ is their normalized sum, together they give
$\sqrt{\binom tr}\ket{D_r^t}$. The overall factor is $2^{-t/2}$.
\end{proof}

The key acts on rung $r$ only through the phase $\zeta^{an_r}$ (Remark~\ref{rem:Wt}). Averaging over
keys therefore comes down to averaging a single \jarg{root of unity}.

\begin{lemma}[\jarg{Survival factor}]\label{lem:survival}
For an integer $\mu$, define the \jarg{survival factor}
\[
  S(\mu)=\frac1K\sum_{a=0}^{K-1}\zeta^{a\mu}.
\]
By the classical orthogonality of the \jarg{characters} of $\Z_K$, the $K$ equally spaced phases
$\zeta^{a\mu}$ cancel unless they all coincide: $S(\mu)=1$ if $K\mid\mu$, and $S(\mu)=0$ otherwise.
\end{lemma}
\begin{proof}
If $K$ divides $\mu$, every term $\zeta^{a\mu}$ equals $1$, and the average is $1$. Otherwise
$\zeta^\mu\ne1$, and the sum is a finite \jarg{geometric series},
\[
  S(\mu)=\frac1K\,\frac{\zeta^{K\mu}-1}{\zeta^\mu-1}=0,
\]
since $\zeta^{K\mu}=1$.
\end{proof}

Combining the two lemmas gives the \jarg{selection rule}.

\begin{lemma}[Erasure condition]\label{lem:erasure}
For phase-randomized coherent states, Cao, Zhang, Lo and Ma~\cite{cao2015} showed that averaging over $N$
equally spaced phases keeps the \jarg{Fock} \jarg{coherence} $\dyad nm$ exactly when $n\equiv m\pmod N$. The same
rule holds here, with the \jarg{charge} in place of the photon number; we extend it to \jarg{carriers} of
\jarg{charge} $g$ and $t$ copies. The \jarg{twirl} multiplies $\dyad{D_r^t}{D_s^t}$ by $S(n_r-n_s)$, so it keeps that \jarg{coherence}
exactly when $K$ divides $n_r-n_s$, that is, exactly when $d_0$ divides $r-s$. In particular, the
\jarg{coherence} joining rung $r$ ($1\le r\le t$) to rung $0$, of \jarg{charge} $n_r$, survives exactly when
$d_0\mid r$, and the first to survive has \jarg{charge} $n_{d_0}=L$. Hence $n_t<L$ exactly when $t<d_0$,
and then the \jarg{twirl} removes every term that depends on $\phi$.
\end{lemma}
\begin{proof}
By Remark~\ref{rem:Wt}, $V_a^{\otimes tg}\ket{D_r^t}=\zeta^{an_r}\ket{D_r^t}$. Conjugating
$\dyad{D_r^t}{D_s^t}$ by the key therefore multiplies it by $\zeta^{a(n_r-n_s)}$, and averaging over
$a$ gives $S(n_r-n_s)$, which by Lemma~\ref{lem:survival} is $1$ when $K\mid(n_r-n_s)$ and $0$
otherwise. To turn this into a condition on rungs, write $f=\gcd(K,g)$, $K=fd_0$ and $g=fg'$, so that
$\gcd(d_0,g')=1$. Then
\[
  K\mid (r-s)g\iff d_0\mid g'(r-s)\iff d_0\mid(r-s).
\]
For $s=0$ the least positive $r$ is $d_0$, whose \jarg{charge} is $gd_0=L$. If $t<d_0$, any two distinct
rungs have $0<\lvert r-s\rvert\le t<d_0$, so no \jarg{coherence} between distinct rungs survives. Only the
diagonal terms remain, and by Lemma~\ref{lem:ladder} their weights $2^{-t}\binom tr$ do not depend on
$\phi$.
\end{proof}

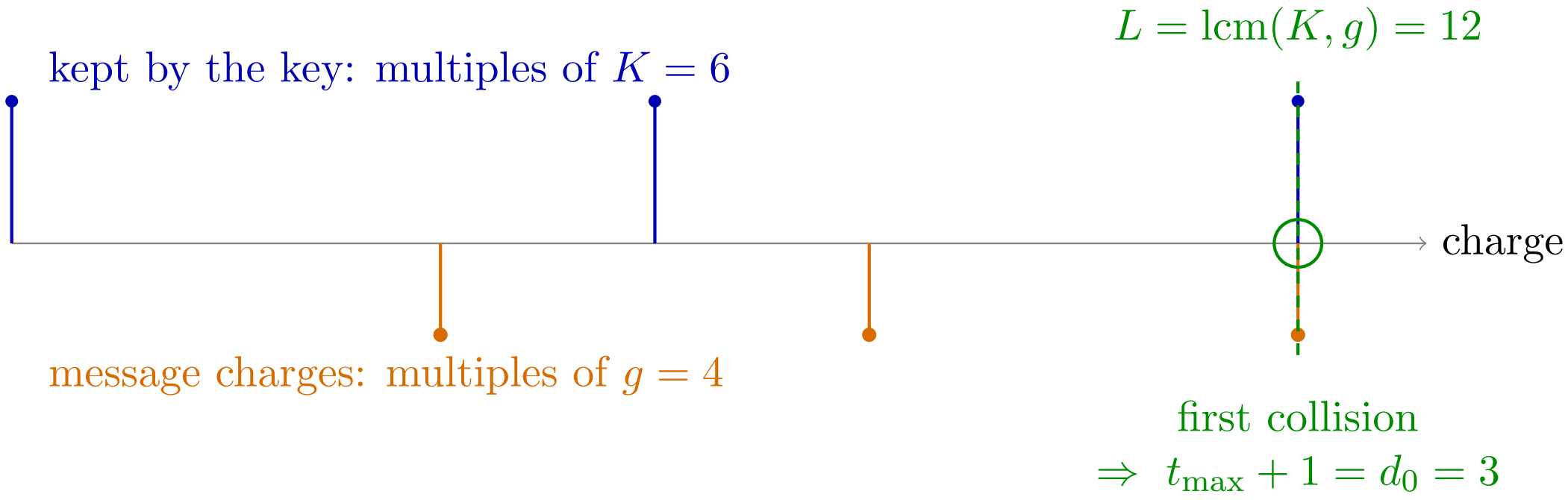
\begin{figure}[t]
\centering
\begin{tikzpicture}[x=0.95cm,y=0.9cm]
  \draw[->,gray] (0,0) -- (13.2,0) node[right,black]{charge};
  \foreach \m in {0,6,12}{
    \draw[blue!70!black,thick] (\m,0) -- (\m,1.4);
    \fill[blue!70!black] (\m,1.4) circle (1.6pt);
  }
  \node[blue!70!black,anchor=west] at (0.2,1.7) {kept by the key: multiples of $K=6$};
  \foreach \m in {4,8,12}{
    \draw[orange!85!black,thick] (\m,0) -- (\m,-0.9);
    \fill[orange!85!black] (\m,-0.9) circle (1.8pt);
  }
  \node[orange!85!black,anchor=west] at (0.2,-1.3) {message charges: multiples of $g=4$};
  \draw[green!55!black,dashed,thick] (12,-1.1) -- (12,1.6);
  \draw[green!55!black,thick] (12,0) circle (6pt);
  \node[green!55!black,anchor=south] at (12,1.75) {$L=\lcm(K,g)=12$};
  \node[green!55!black,anchor=north,align=center] at (12,-1.4) {first collision\\ $\Rightarrow\ t_{\max}+1=d_0=3$};
\end{tikzpicture}
\caption{The threshold as a collision of \jarg{charges} (here $K=6$, $g=4$, $\gcd(K,g)=2$). The message \jarg{charges}
are the multiples of $g$ (orange); the key average keeps only \jarg{charges} that are multiples of $K$
(blue). Every message \jarg{charge} is removed until the message first reaches a kept \jarg{charge}, at
$L=\lcm(K,g)=12$, which takes $d_0=K/\gcd(K,g)=3$ copies. A shared factor makes the two sets meet
sooner and lowers the threshold.}
\label{fig:lattice}
\end{figure}

Figure~\ref{fig:lattice} draws the \jarg{selection rule} as a collision of \jarg{charges}.

For the simplest \jarg{carrier}, the \jarg{selection rule} gives a key count directly.

\begin{corollary}[Key count, unit \jarg{charge}]\label{cor:keycount}
We note the following consequence: for a single-qubit \jarg{carrier}, one more key than copies suffices.
With $g=1$, $K=t+1$ keys hide $t$ copies.
\end{corollary}
\begin{proof}
With $g=1$, $\gcd(K,1)=1$, so $d_0=K=t+1>t$, and Lemma~\ref{lem:erasure} applies.
\end{proof}

\section{The channel and the security metric}

This section collects the properties of the channel that the main results use: how many keys it
effectively has (Lemma~\ref{lem:effkey}), why more copies can never leak less
(Lemma~\ref{lem:mono}), and its explicit form on $W_t$ (Lemma~\ref{lem:comb}). Remark~\ref{rem:alphabet}
then separates what depends on the \jarg{alphabet} from what does not.

\begin{lemma}[Effective key]\label{lem:effkey}
We make the following observation: when $g$ and $K$ share a factor, several key labels act
identically on the message. On a \jarg{carrier} the key acts only through the factor $\zeta^{ag}$ on $\ob$
(Definition~\ref{def:key}). The $K$ labels produce exactly $d_0$ distinct factors, each from
$\gcd(K,g)$ labels, so the key the message actually sees is uniform on $d_0$ values and has entropy
$\log_2d_0$.
\end{lemma}
\begin{proof}
Write $f=\gcd(K,g)$, $K=fd_0$ and $g=fg'$, with $\gcd(g',d_0)=1$. Then
$\zeta^{ag}=e^{2\pi i\,ag/K}=e^{2\pi i\,ag'/d_0}$, which depends on $a$ only through $ag'\bmod d_0$. As
$a$ runs over $\Z_K$, $a\bmod d_0$ takes each value in $\Z_{d_0}$ exactly $K/d_0=f$ times, and
multiplication by $g'$ permutes $\Z_{d_0}$ because $g'$ is coprime to $d_0$. So $ag'\bmod d_0$ also
takes each of the $d_0$ values exactly $f$ times. A uniform distribution on $d_0$ values has entropy
$\log_2d_0$.
\end{proof}

The next lemma is the reason a copy threshold exists at all: once the leakage is positive, it
stays positive.

\begin{lemma}[Monotonicity in $t$]\label{lem:mono}
As a folklore consequence of \jarg{Helstrom's theorem}~\cite{helstrom1969,helstrom1976}, an additional copy
can only help the eavesdropper, since she may always discard it. For any two messages
$\phi,\theta$,
\[
  \Delta\big(\sigma_{t+1}(\phi),\sigma_{t+1}(\theta)\big)\ge\Delta\big(\sigma_t(\phi),\sigma_t(\theta)\big),
\]
and therefore $\varepsilon_{t+1}\ge\varepsilon_t$.
\end{lemma}
\begin{proof}
By \jarg{Helstrom's theorem}, the \jarg{trace distance} is the best bias of a two-outcome measurement:
\[
  \Delta(\rho,\sigma)=\max_{0\le E\le I}\Tr\big[E(\rho-\sigma)\big].
\]
Here $I$ is the identity, and the measurement is the pair $\{E,I-E\}$: outcome $E$ means
``guess $\rho$''. The condition $0\le E\le I$ says that $E$ is \jarg{Hermitian} with eigenvalues in
$[0,1]$, and $\Tr[E(\rho-\sigma)]$ is the probability of guessing $\rho$ when the state is $\rho$,
minus the probability of guessing $\rho$ when it is $\sigma$.
The key acts on the $t+1$ \jarg{carriers} as $V_a^{\otimes(t+1)g}=V_a^{\otimes tg}\otimes V_a^{\otimes g}$, a
product over \jarg{carriers}, and the rotation on the last \jarg{carrier} disappears under the \jarg{partial trace} over
it. Since the untwirled copies form a product state, it follows that
$\Tr_{t+1}\sigma_{t+1}(\phi)=\sigma_t(\phi)$. Now let $E$ be optimal for $t$ copies. Then
$E\otimes I$ is an admissible measurement on $t+1$ copies, and
\[
  \Tr\big[(E\otimes I)\big(\sigma_{t+1}(\phi)-\sigma_{t+1}(\theta)\big)\big]
  =\Tr\big[E\big(\sigma_t(\phi)-\sigma_t(\theta)\big)\big]=\Delta\big(\sigma_t(\phi),\sigma_t(\theta)\big).
\]
The maximum over all measurements on $t+1$ copies is at least this. Taking the supremum over pairs
in $\mathcal A$ gives $\varepsilon_{t+1}\ge\varepsilon_t$.
\end{proof}

The \jarg{selection rule} of Lemma~\ref{lem:erasure} acts on single \jarg{coherences}. Collected over all of
$W_t$, it gives the channel in closed form.

\begin{lemma}[\jarg{Charge-superselection identity}]\label{lem:comb}
The following identity is the discrete-phase-randomization identity of Cao, Zhang, Lo and
Ma~\cite{cao2015}, which we write as a \jarg{pinching} on $W_t$ for \jarg{carriers} of \jarg{charge} $g$. The \jarg{twirl} is a block
projection: it keeps exactly the \jarg{coherences} whose \jarg{charge} difference is a multiple of $K$. For any
operator $X$ on $W_t$,
\[
  \mathcal T_t(X)=\sum_{K\mid(n_r-n_s)}P_r\,X\,P_s ,
\]
and in particular the eavesdropper holds
\[
  \sigma_t(\phi)=2^{-t}\sum_{K\mid(n_r-n_s)}\sqrt{\tbinom tr\tbinom ts}\,e^{i(r-s)\phi}\dyad{D_r^t}{D_s^t}.
\]
\end{lemma}
\begin{proof}
On $W_t$ the key is diagonal, $V_a^{\otimes tg}=\sum_r\zeta^{an_r}P_r$ (Remark~\ref{rem:Wt}).
Substituting into the \jarg{twirl} and collecting the $(r,s)$ term gives
\[
  \mathcal T_t(X)=\sum_{r,s}\Big(\frac1K\sum_{a=0}^{K-1}\zeta^{a(n_r-n_s)}\Big)P_rXP_s
  =\sum_{r,s}S(n_r-n_s)\,P_rXP_s ,
\]
and by Lemma~\ref{lem:survival} the factor $S(n_r-n_s)$ is $1$ when $K\mid(n_r-n_s)$ and $0$
otherwise. Applying this to the \jarg{projector} onto the state of Lemma~\ref{lem:ladder} gives
$\sigma_t(\phi)$.
\end{proof}

The location of the threshold involves only $g$ and $K$. Whether a particular \jarg{alphabet} is exposed
beyond it is a separate question.

\begin{remark}[\jarg{Alphabet} and threshold]\label{rem:alphabet}
The threshold depends on $g$ and $K$ only. An \jarg{alphabet} stays hidden at every $t$ exactly when
$d_0\delta\in2\pi\Z$ for every pair of its phases (Theorem~\ref{thm:threshold}(iii)). For the uniform
$m$-point \jarg{alphabet} this happens exactly when $m\mid d_0$: there $\delta=2\pi(\ell-\ell')/m$, so
$d_0\delta=2\pi d_0(\ell-\ell')/m$, which lies in $2\pi\Z$ for all $\ell,\ell'$ exactly when $m$ divides $d_0$.
\end{remark}

\section{Main results}

\subsection{The copy threshold for general $g$ and $K$}

With the channel in closed form, the threshold can be read off. Theorem~\ref{thm:threshold} locates it
and gives the leakage at \jarg{onset}; the results after it show that the hiding is \jarg{information-theoretic},
that uniform cyclic keys are the best possible, and what it would cost to hide arbitrary qubit states
instead of phases.

\begin{theorem}[Exact hiding and threshold]\label{thm:threshold}
We now state the main result. Bouda and Bu\v zek~\cite{boudabuzek2003} showed that identical copies
under one key can leak, and Bouda, Sedl\'ak and Ziman~\cite{bsz2020} studied Haar and $k$-design
keys for multi-photon pulses, without a phase-key threshold. Here, below $d_0$ copies every message
\jarg{coherence} cancels exactly, and at $d_0$ copies exactly one \jarg{coherence} survives: a \jarg{GHZ coherence} of
weight $2^{1-d_0}$. Precisely:
\begin{enumerate}
  \item[(i)] For $t<d_0$, $\sigma_t(\phi)=\omega_t$ for every $\phi$, so $\varepsilon_t=0$. The copy
  threshold is
  \[
    t_{\max}=\frac{K}{\gcd(K,g)}-1=d_0-1.
  \]
  \item[(ii)] At $t=d_0$, any two messages are separated by
  \[
    \Delta\big(\sigma_{d_0}(\phi),\sigma_{d_0}(\theta)\big)=2^{1-d_0}\Big\lvert\sin\frac{d_0\delta}{2}\Big\rvert .
  \]
  \item[(iii)] Two messages are indistinguishable at every $t$ exactly when
  $e^{id_0\phi}=e^{id_0\theta}$; otherwise they are separated for every $t\ge d_0$.
\end{enumerate}
\end{theorem}
\begin{proof}
By Lemma~\ref{lem:comb}, $\phi$ enters $\sigma_t(\phi)$ only through the \jarg{coherences} that survive the
\jarg{twirl}.

(i) By Lemma~\ref{lem:erasure}, the \jarg{coherence} between rungs $r$ and $s$ survives exactly when
$d_0\mid(r-s)$, so the least positive $\lvert r-s\rvert$ that survives is $d_0$. For $t<d_0$ only the
diagonal $r=s$ survives, and $\sigma_t(\phi)=\omega_t$. Together with (ii), which shows that $t=d_0$
leaks, this gives $t_{\max}=d_0-1$.

(ii) At $t=d_0$ the only new surviving pair is $(r,s)=(0,d_0)$, with its conjugate. Its binomial
factor is $\sqrt{\binom{d_0}{0}\binom{d_0}{d_0}}=1$, its phase is $e^{id_0\phi}$, and its \jarg{charge}
is $L$. The diagonal parts of $\sigma_{d_0}(\phi)$ and $\sigma_{d_0}(\theta)$ agree, so
\[
  \sigma_{d_0}(\phi)-\sigma_{d_0}(\theta)
  =2^{-d_0}\Big[\big(e^{-id_0\phi}-e^{-id_0\theta}\big)\dyad{D_0^{d_0}}{D_{d_0}^{d_0}}+\hc\Big].
\]
This is a rank-two \jarg{Hermitian} operator with eigenvalues $\pm2^{-d_0}\lvert e^{id_0\phi}-e^{id_0\theta}\rvert$.
Its \jarg{trace norm} is $2^{1-d_0}\lvert e^{id_0\phi}-e^{id_0\theta}\rvert=2^{2-d_0}\lvert\sin(d_0\delta/2)\rvert$,
and half of that is the claim.

(iii) A surviving \jarg{coherence} has \jarg{charge} difference $n_r-n_s=qL$ for some integer $q$, and its phase
is $(e^{id_0\phi})^{q}$. If $e^{id_0\phi}=e^{id_0\theta}$, every coefficient of $\sigma_t(\phi)$ and
$\sigma_t(\theta)$ agrees, at every $t$. Otherwise (ii) is positive at $t=d_0$, and
Lemma~\ref{lem:mono} keeps it positive for all $t>d_0$.
\end{proof}

\begin{figure}[t]
\centering
\includegraphics[width=\textwidth]{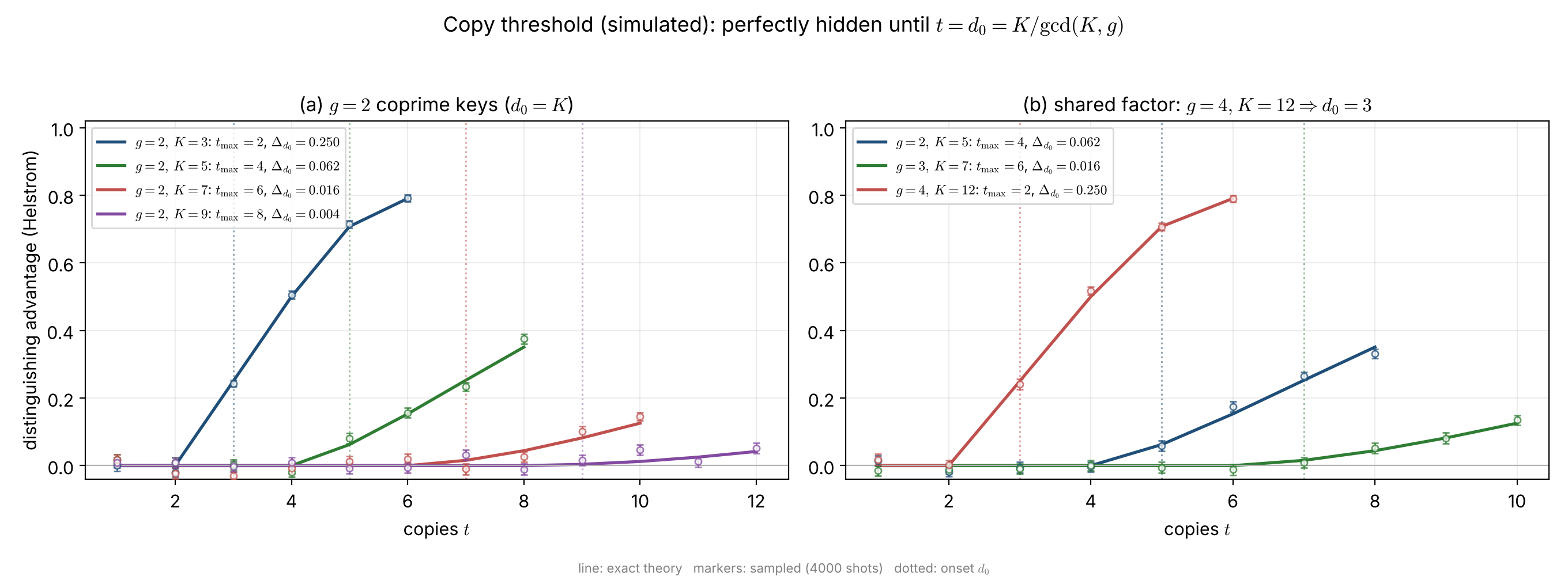}
\caption{Simulated copy threshold. For each $(g,K)$ the states $\sigma_t(\phi)$ and $\sigma_t(\theta)$ are
built by explicit key averaging, and the Helstrom advantage is read out by sampling the optimal
measurement ($4000$ shots; markers) and compared with the exact \jarg{trace distance} (solid lines).
(a)~\jarg{Carriers} with $g=2$ and coprime $K=3,5,7,9$: the advantage is zero through $t_{\max}=K-1$, and the
\jarg{onset} leak $\Delta_{d_0}=2^{1-K}$ shrinks as $K$ grows. (b)~A shared factor lowers the threshold:
$g=4$, $K=12$ has $\gcd(K,g)=4$, so $d_0=3$, and it leaks first despite having the largest $K$; the
coprime pairs $(g,K)=(2,5)$ and $(3,7)$ are shown for comparison. Dotted lines mark the \jarg{onset} $d_0$.}
\label{fig:threshold}
\end{figure}

Figure~\ref{fig:threshold} shows the threshold simulated for several pairs $(g,K)$: the exact zero
below $d_0$ and the \jarg{onset} at $d_0$ appear directly, and panel~(b) shows the effect of a shared factor.

The theorem depends on $g$ and $K$ only through $d_0$. The reason is that a \jarg{carrier} of any size
behaves, under the \jarg{twirl}, like a single qubit.

\begin{lemma}[Reduction to unit \jarg{charge}]\label{lem:reduction}
The key sees a \jarg{carrier} only through the factor it puts on $\ob$, so for the \jarg{twirl} the pair $(g,K)$
behaves as $(1,d_0)$. Relabel the
ends of each \jarg{carrier}, $\zb\mapsto\ket0$ and $\ob\mapsto\ket1$. Under this relabelling the \jarg{charge}-$g$
code with $K$ key labels becomes the single-qubit code ($g=1$) with $d_0$ keys and the same message
phase $\phi$, and every \jarg{trace distance} is unchanged.
\end{lemma}
\begin{proof}
Only $\zb$ and $\ob$ of each \jarg{carrier} are ever occupied, so the relabelling is an \jarg{isometry} on the
occupied space and preserves \jarg{trace distance}. Under it the message \jarg{carrier} becomes
$(\ket0+e^{i\phi}\ket1)/\sqrt2$. The key factor $\zeta^{ag}$ on $\ob$ becomes the single-qubit rotation
$\mathrm{diag}(1,\omega^{b})$ with $\omega=e^{2\pi i/d_0}$ and $b$ uniform on $\Z_{d_0}$
(Lemma~\ref{lem:effkey}). The two twirled ensembles therefore coincide.
\end{proof}

Below the threshold the copies are not merely hard to tell apart; they are identical.

\begin{corollary}[\jarg{Information-theoretic} hiding]\label{cor:holevo}
Applying the \jarg{Holevo bound}~\cite{holevo1973} to Theorem~\ref{thm:threshold}(i): identical states carry
no \jarg{accessible information}. For $t\le t_{\max}$ and any prior $p_\phi$ on the \jarg{alphabet}, the \jarg{Holevo
quantity} $\chi\{p_\phi,\sigma_t(\phi)\}$ vanishes, and so does the \jarg{accessible information}.
\end{corollary}
\begin{proof}
For $t\le t_{\max}$, $\sigma_t(\phi)=\omega_t$ for every $\phi$, so
\[
  \chi=S\Big(\sum_\phi p_\phi\,\omega_t\Big)-\sum_\phi p_\phi\,S(\omega_t)=0 .
\]
By Holevo's theorem, the \jarg{accessible information} is at most $\chi$.
\end{proof}

The cyclic key is one choice among many. We now allow any phase key, with any angles and any
weights, and ask how many copies it hides and how much key it needs.

\begin{theorem}[Phase keys: frame condition and optimality]\label{thm:phasekey}
Part (iii) of this theorem bounds the number of distinct key factors from below; the bound recovers
the Carath\'eodory--\jarg{Toeplitz} rank bound~\cite{caratheodory1907,caratheodory1911,toeplitz1911}, and the
case of equality is the uniqueness of \jarg{Szeg\H{o} quadrature} for the uniform measure on the circle
(Jones, Nj\aa stad and Thron~\cite{jones1989}). The proof is self-contained and uses only the Fej\'er
kernel. Let the
key label $J$ take the values $k=1,\dots,M$ with weights $p_k>0$, and let key $k$ rotate each qubit by
$\mathrm{diag}(1,e^{i\alpha_k})$, so that on a \jarg{carrier} it multiplies $\ob$ by $z_k=e^{ig\alpha_k}$. Write
\[
  \widehat\mu(q)=\sum_kp_k\,z_k^{\,q},\qquad \mathbf k_k=(1,z_k,\dots,z_k^{\,t})^{\mathsf T},
\]
and say that the key \emph{hides} $t$ copies if $\sigma_t(\phi)$ is the same for every
$\phi\in[0,2\pi)$.
\begin{enumerate}
  \item[(i)] The key hides $t$ copies exactly when $\widehat\mu(q)=0$ for $q=1,\dots,t$; equivalently,
  when the key vectors resolve the identity on $\C^{t+1}$,
  \[
    \sum_kp_k\,\mathbf k_k\mathbf k_k^\dagger=I_{t+1}.
  \]
  \item[(ii)] Let $t_0$ be the least $q\ge1$ with $\widehat\mu(q)\ne0$. The key hides every $t<t_0$, and at
  $t=t_0$
  \[
    \Delta\big(\sigma_{t_0}(\phi),\sigma_{t_0}(\theta)\big)
    =2^{1-t_0}\,\lvert\widehat\mu(t_0)\rvert\,\Big\lvert\sin\frac{t_0\delta}{2}\Big\rvert .
  \]
  \item[(iii)] If the key hides $t$ copies, every value of $z$ carries total weight at most $1/(t+1)$.
  Hence the key uses at least $t+1$ distinct factors and $H(J)\ge\log_2(t+1)$, with equality exactly
  when $J$ is uniform on $t+1$ labels whose factors $z_k$ form a rotated regular $(t+1)$-gon.
\end{enumerate}
\end{theorem}
\begin{proof}
(i) Key $k$ multiplies a string with $n$ ones by $e^{in\alpha_k}$, so on $W_t$ it multiplies rung $r$ by
$z_k^{\,r}$. As in the proof of Lemma~\ref{lem:comb}, the key average therefore multiplies the
\jarg{coherence} $\dyad{D_r^t}{D_s^t}$ by $\widehat\mu(r-s)$, and the $(r,s)$ entry of $\sigma_t(\phi)$ is
\[
  2^{-t}\sqrt{\tbinom tr\tbinom ts}\;\widehat\mu(r-s)\,e^{i(r-s)\phi}.
\]
This is the same for every $\phi$ exactly when $\widehat\mu(q)=0$ for $1\le\lvert q\rvert\le t$, and since
$\widehat\mu(-q)=\overline{\widehat\mu(q)}$ it suffices to take $q>0$. The $(r,s)$ entry of
$\sum_kp_k\mathbf k_k\mathbf k_k^\dagger$ is $\sum_kp_kz_k^{\,r}\bar z_k^{\,s}=\widehat\mu(r-s)$, so the
same condition says that this matrix is $I_{t+1}$.

(ii) For $t<t_0$ every off-diagonal factor vanishes, by (i). At $t=t_0$ the only entries that depend on
$\phi$ are $(t_0,0)$ and its conjugate, with coefficient $2^{-t_0}\widehat\mu(t_0)e^{it_0\phi}$. The
eigenvalue computation in the proof of Theorem~\ref{thm:threshold}(ii) then gives the stated distance.

(iii) Fix one of the factors, $z_0$, and let $W(z_0)$ be the total weight of the labels with
$z_k=z_0$. The Fej\'er kernel
\[
  F(z)=\frac1{t+1}\,\Big\lvert\sum_{q=0}^{t}(z\bar z_0)^q\Big\rvert^2
  =\sum_{q=-t}^{t}\Big(1-\frac{\lvert q\rvert}{t+1}\Big)(z\bar z_0)^q
\]
is nonnegative on the circle and equals $t+1$ at $z=z_0$. Averaging it over the key and using (i),
\[
  1=\sum_{q=-t}^{t}\Big(1-\frac{\lvert q\rvert}{t+1}\Big)\bar z_0^{\,q}\,\widehat\mu(q)
  =\sum_kp_k\,F(z_k)\ \ge\ (t+1)\,W(z_0),
\]
because only $q=0$ survives on the left and every term on the right is nonnegative. So every factor
carries weight at most $1/(t+1)$, at least $t+1$ distinct factors are needed, and the min-entropy of
the factor $Z$ is at least $\log_2(t+1)$. Since $Z$ is a function of $J$, $H(J)\ge H(Z)\ge\log_2(t+1)$.
Equality forces $J$ to be a function of $Z$ (no two labels share a factor) and $Z$ to have Shannon
entropy equal to its min-entropy, that is, $J$ uniform on exactly $t+1$ labels with distinct factors.
By (i) these satisfy $\sum_kz_k^{\,q}=0$ for $q=1,\dots,t$; by Newton's identities their elementary
symmetric functions of degree $1,\dots,t$ vanish, so they are the roots of $z^{t+1}-c$ with
$\lvert c\rvert=1$, a rotated regular $(t+1)$-gon. Conversely, uniform weights on such a polygon give
$\widehat\mu(q)=0$ for $q=1,\dots,t$.
\end{proof}

\begin{remark}[\jarg{Quadrature}]\label{rem:quadrature}
A $K$-node rule with positive weights is exact for every \jarg{trigonometric polynomial} of degree at most
$K-1$ exactly when its \jarg{moments} vanish for $1\le\lvert q\rvert\le K-1$, that is, when it hides $K-1$
copies (Theorem~\ref{thm:phasekey}(i) with $g=1$). Theorem~\ref{thm:phasekey}(iii) therefore reproves two
classical facts: the \jarg{periodic trapezoidal rule} is exact~\cite{trefethen2014}, and up to rotation it is
the only such rule, which is the uniqueness of \jarg{Szeg\H{o} quadrature}~\cite{jones1989}.
\end{remark}

For the cyclic keys of Definition~\ref{def:key} the theorem settles which weightings work. A
non-uniform weighting can still hide some copies, but none hides more than the uniform one.

\begin{corollary}[Cyclic keys]\label{cor:uniform}
Draw the cyclic key $a\in\{0,\dots,K-1\}$ with weights $p_a\ge0$.
\begin{enumerate}
  \item[(i)] With angles $\alpha_a=2\pi a/K$, the factor on $\ob$ is $\zeta^{ag}$, which takes only the
  $d_0$ values of the $d_0$-th \jarg{roots of unity}. No weighting hides $d_0$ copies. A weighting hides
  $d_0-1$ copies exactly when the effective key of Lemma~\ref{lem:effkey} is uniform on its $d_0$
  values; when $\gcd(K,g)=1$ this means $p_a=1/K$, the weighting of maximum entropy.
  \item[(ii)] With the refined angles $\alpha_a=2\pi a/(gK)$, the factor on $\ob$ is $\zeta^a$, and the
  uniform weighting hides $K-1$ copies, the most any $K$-label key can hide.
\end{enumerate}
Weightings that are not optimal may still hide fewer copies. For example, for $K=4$ and $g=1$,
weight $\tfrac12$ on $a=0$ and on $a=2$ hides one copy, but not two.
\end{corollary}
\begin{proof}
(i) Every factor satisfies $(\zeta^{ag})^{d_0}=\zeta^{aL}=1$, since $K\mid L$; so $\widehat\mu(d_0)=1$ and,
by Theorem~\ref{thm:phasekey}(i), no weighting hides $d_0$ copies. To hide $d_0-1$ copies, by
Theorem~\ref{thm:phasekey}(iii) each of the $d_0$ factors carries weight at most $1/d_0$; since the weights
sum to $1$, each carries exactly $1/d_0$, which is the statement that the effective key is uniform.
Conversely, a uniform effective key gives $\widehat\mu(q)=S(qg)=0$ for $1\le q<d_0$
(Lemma~\ref{lem:erasure}). When $\gcd(K,g)=1$, $d_0=K$ and the $K$ factors are distinct, so every
$p_a=1/K$.

(ii) The factors $\zeta^a$ form a regular $K$-gon, so uniform weights give $\widehat\mu(q)=S(q)=0$ for
$1\le q\le K-1$. By Theorem~\ref{thm:phasekey}(iii), hiding $K$ copies would need $K+1$ distinct factors.

For the example, $\widehat\mu(1)=\tfrac12(1+\zeta^2)=\tfrac12(1-1)=0$, while
$\widehat\mu(2)=\tfrac12(1+\zeta^4)=1$.
\end{proof}

The phase source is cheap because the messages are restricted to phases. Hiding every qubit state
costs much more. The bound below appears as Lemma~6.4 of Broadbent, Gonz\'alez-Guill\'en and
Schuknecht~\cite{bgs2022}, for symmetric unitary $t$-designs, where it is proved by counting designs;
we include it, with a short proof through the \jarg{Choi rank}, for completeness.

\begin{proposition}[Price of the restricted source]\label{prop:price}
Ambainis, Mosca, Tapp and de Wolf~\cite{ambainis2000} and, independently, Boykin and
Roychowdhury~\cite{boykin2003} (arXiv 2000) showed that randomizing every state in dimension $d$
requires $d^2$ unitaries. We apply this to the \jarg{symmetric space} $\Sym^t(\C^2)$, of dimension $d=t+1$. Hiding every
pure qubit state forces the \jarg{twirl} to depolarize that space completely, which needs $(t+1)^2$ \jarg{Kraus
operators}. Precisely, for single-qubit \jarg{carriers} ($g=1$): if a reused key $\{p_k,U_k\}_{k=1}^M$ hides $t$
copies of every pure qubit state, then the \jarg{twirl} is \jarg{completely depolarizing} on $\Sym^t(\C^2)$ and
$M\ge(t+1)^2$. The phase source needs only $K=t+1$.
\end{proposition}
\begin{proof}
Write $\mathcal E(X)=\sum_kp_kU_k^{\otimes t}XU_k^{\dagger\otimes t}$. Hiding means
$\mathcal E(\proj\psi^{\otimes t})=\rho_0$ for every $\psi$, with $\rho_0$ fixed.

\emph{Spanning.} If $\Tr(A\proj\psi^{\otimes t})=0$ for every $\psi$, this is a polynomial identity in
$\psi$ and $\bar\psi$ whose monomials are independent; \jarg{polarizing} gives
$\bra\varphi^{\otimes t}A\ket\psi^{\otimes t}=0$ for all $\varphi,\psi$. The states $\ket\psi^{\otimes t}$
span $\Sym^t$, so $A=0$ there. Hence the operators $\proj\psi^{\otimes t}$ span all operators on
$\Sym^t$, and by linearity $\mathcal E(X)=\Tr(X)\,\rho_0$.

\emph{\jarg{Fixed point}.} Each $U_k^{\otimes t}$ preserves $\Sym^t$, so the \jarg{projector} $\Pi_t$ onto it satisfies
$\mathcal E(\Pi_t)=\Pi_t$. Also $\mathcal E(\Pi_t)=\Tr(\Pi_t)\rho_0=(t+1)\rho_0$. Thus
$\rho_0=\Pi_t/(t+1)$, and $\mathcal E$ is \jarg{completely depolarizing} on $\Sym^t$.

\emph{\jarg{Choi rank}}~\cite{choi1975}. The \jarg{completely depolarizing} channel in dimension $d$ has a \jarg{Choi
operator} proportional to $I_{d^2}$, of rank $d^2$. The \jarg{Kraus operators} $\sqrt{p_k}\,U_k^{\otimes t}$
give \jarg{Choi rank} at most $M$, so $M\ge(t+1)^2$. The phase source, by contrast, needs only
$K=t+1$ (Corollary~\ref{cor:uniform}(ii)).
\end{proof}

For the phase source itself the phase key is close to the best possible key of any kind. Even keys
that entangle the copies with an ancilla cannot use fewer than $t+1$ labels, and their entropy is
bounded below by that of the rung weights.

\begin{theorem}[Key count and key entropy for arbitrary keys]\label{thm:generalkey}
Let the messages be all $\phi\in[0,2\pi)$, or a uniform \jarg{alphabet} with $m\ge t+1$ points. Let the key
label $J$ take the values $k$ with weights $p_k$, and let key $k$ apply a unitary $R_k$ to the $t$
\jarg{carriers} together with an ancilla in a fixed state $\tau$; the $R_k$ need not be products and may
entangle. If
\[
  \sum_kp_k\,R_k\big(\proj{\psi_{g,\phi}}^{\otimes t}\otimes\tau\big)R_k^\dagger
\]
is the same for every message, then
\[
  \lvert\operatorname{supp}J\rvert\ge t+1,\qquad H(J)\ge H\big(\mathrm{Bin}(t,\tfrac12)\big).
\]
\end{theorem}
\begin{proof}
Let $\Omega$ be the common output. At any fixed message, $\Omega=\sum_kp_k\Omega_k$, where each $\Omega_k$
is a unitary image of a \jarg{pure state} times $\tau$, so its rank equals that of $\tau$
and its entropy is $S(\tau)$. Hence
\[
  \operatorname{rank}\Omega\le\lvert\operatorname{supp}J\rvert\operatorname{rank}\tau,\qquad
  S(\Omega)\le H(J)+S(\tau).
\]
Since $\Omega$ does not depend on the message, it also equals the output for the message-averaged
input. Averaging over $\phi$ removes every \jarg{coherence} $\dyad{D_r^t}{D_s^t}$ with $0<\lvert r-s\rvert\le t$:
on the circle by direct integration, and on a uniform \jarg{alphabet} with $m\ge t+1$ points by
the identity of Lemma~\ref{lem:survival} with $m$ in place of $K$, since $m\nmid(r-s)$. The averaged input is $\omega_t\otimes\tau$, and by
Lemma~\ref{lem:ladder} $\omega_t=2^{-t}\sum_r\binom tr P_r$ has rank $t+1$ and entropy
$H(\mathrm{Bin}(t,\tfrac12))$. So
\[
  \Omega=\sum_kp_k\,R_k(\omega_t\otimes\tau)R_k^\dagger .
\]
The support of a sum of positive operators contains the support of each summand, so
$\operatorname{rank}\Omega\ge(t+1)\operatorname{rank}\tau$, and concavity of entropy gives
$S(\Omega)\ge S(\omega_t)+S(\tau)=H(\mathrm{Bin}(t,\tfrac12))+S(\tau)$. Combining the two pairs of bounds
removes $\tau$ and gives the claim.
\end{proof}

The mechanism is \jarg{dephasing}: averaging over the message leaves only the $t+1$ rung weights, so a
mixture of fewer than $t+1$ pure key outputs cannot reproduce it. For large $t$,
$H(\mathrm{Bin}(t,\tfrac12))=\tfrac12\log_2(\pi et/2)+o(1)$, about half of the $\log_2(t+1)$ bits of the
cyclic key, which is optimal among phase keys (Theorem~\ref{thm:phasekey}). Whether a general key can
use fewer than $\log_2(t+1)$ bits for $t\ge2$ is an open question.

\begin{remark}[Exact vs approximate]\label{rem:approx}
Exact randomization with \jarg{designs} is studied by Dankert, Cleve, Emerson and Livine~\cite{dankert2009}
and by Broadbent, Gonz\'alez-Guill\'en and Schuknecht~\cite{bgs2022}; approximate randomization by
Hayden, Leung, Shor and Winter~\cite{hayden2004} and by Ambainis and Smith~\cite{ambainissmith2004}. The
copy threshold is the zero-error end of that range. For $t=1$, $M\ge4$, attained by the \jarg{Pauli}
operators; for $t=2$, $M\ge9$, against $K=3$ for the phase source. The bound $M\ge(t+1)^2$ is
Proposition~\ref{prop:price} (Lemma~6.4 of~\cite{bgs2022}). For $t=1$ the \jarg{Pauli twirl} attains it:
\[
  \tfrac14\sum_{P\in\{I,X,Y,Z\}}P\,A\,P=\tfrac12\Tr(A)\,I ,
\]
because each \jarg{Pauli} $\sigma\ne I$ commutes with $I$ and with itself and anticommutes with the other two,
so $\sum_PP\sigma P=0$, while $\sum_PPIP=4I$. The approximate statements with $O(n)$ key bits are
cited results, not claims of this paper.
\end{remark}

\subsection{The realized case: $g=2$, $K$ odd}

We now specialize to the two-qubit \jarg{carrier}, $(\ket{00}+e^{i\phi}\ket{11})/\sqrt2$, which is the case we
realize. Here the parity of $K$ decides everything.

\begin{corollary}[\jarg{Charge}-2 phase \jarg{coherence} under odd $K$]\label{cor:g2}
We note the following consequence of Theorem~\ref{thm:threshold}: for $g=2$, an odd number of keys
keeps the full threshold. If $K$ is odd, then
\[
  t_{\max}=K-1,
\]
the \jarg{onset} at $t=K$ is
\[
  \Delta=2^{1-K}\Big\lvert\sin\frac{K\delta}{2}\Big\rvert ,
\]
and the \jarg{onset} \jarg{coherence} has \jarg{charge} $L=2K$. If $K$ is even, the threshold falls to $t_{\max}=K/2-1$,
and the \jarg{onset} at $t=K/2$ is $2^{1-K/2}\lvert\sin(K\delta/4)\rvert$.
\end{corollary}
\begin{proof}
Take $g=2$ in Theorem~\ref{thm:threshold}. If $K$ is odd, $\gcd(K,2)=1$, so $d_0=K$ and
$L=\lcm(K,2)=2K$. If $K$ is even, $\gcd(K,2)=2$, so $d_0=K/2$ and $L=K$. In both cases
$t_{\max}=d_0-1$ and the \jarg{onset} is $2^{1-d_0}\lvert\sin(d_0\delta/2)\rvert$.
\end{proof}

The same arithmetic holds for any \jarg{carrier} size, and gives a design rule.

\begin{corollary}[\jarg{Coprimality} design rule]\label{cor:coprime}
A common factor between the \jarg{carrier} size and the key count wastes keys. For a fixed $K$, $d_0=K$
exactly when $\gcd(K,g)=1$; a common factor $f=\gcd(K,g)>1$ leaves $d_0=K/f$, so a fraction $1-1/f$ of
the key labels are wasted. For a fixed $g$, the refined angles $2\pi a/(gK)$ restore the full
threshold $K-1$.
\end{corollary}
\begin{proof}
By Definition~\ref{def:derived}, $d_0=K/f$. By Lemma~\ref{lem:effkey}, each of the $d_0$ effective key
values comes from $f$ labels, so only $K/f$ of the $K$ labels act differently and a fraction $1-1/f$
duplicate others. The refined angles are Corollary~\ref{cor:uniform}(ii).
\end{proof}

\subsection{The leakage at every copy number}

Theorem~\ref{thm:threshold} gives the leakage at the \jarg{onset}. Beyond it, the leakage still has a closed
form, for the unbalanced message of Definition~\ref{def:unbalanced} and at every $t$.

\begin{theorem}[Exact leakage for all $t$]\label{thm:allt}
We prove the following using \jarg{Helstrom's theorem}~\cite{helstrom1969} and the block decomposition of
Lemma~\ref{lem:comb}. The eavesdropper's state splits into blocks labelled by the \jarg{charge residue}
$c=n\bmod K$, each holding a single \jarg{pure state}, and the leakage is the sum of the distances between
two \jarg{pure states}, one block at a time. Precisely, let the messages be
$\sqrt p\,\zb+\sqrt{1-p}\,e^{i\phi}\ob$, write $b_r=\binom tr p^{t-r}(1-p)^r$ for the rung weights, and
set
\[
  q_c=\sum_{n_r\equiv c}b_r,\qquad a_c(\delta)=\sum_{n_r\equiv c}b_r\,e^{ir\delta},
\]
where the sums run over the rungs with $n_r\equiv c\pmod K$. Then the distinguishability of two
messages $\phi,\theta$, $\Delta=\Delta\big(\sigma_t(\phi),\sigma_t(\theta)\big)$ (Definition~\ref{def:leakage}),
is
\[
  \Delta=\sum_{c=0}^{K-1}\sqrt{q_c^2-\lvert a_c(\delta)\rvert^2}.
\]
An optimal attack first measures the \jarg{charge residue} $c$, whose statistics $q_c$ do not depend on
$\phi$, and then discriminates optimally inside block $c$.
\end{theorem}
\begin{proof}
By the argument of Lemma~\ref{lem:ladder}, the $t$ copies are
$\ket{\Psi_\phi}=\sum_r\sqrt{b_r}\,e^{ir\phi}\ket{D_r^t}$. Lemma~\ref{lem:comb} keeps
$\dyad{D_r^t}{D_s^t}$ exactly when $n_r\equiv n_s\pmod K$, so
\[
  \sigma_t(\phi)=\sum_c\proj{u_c(\phi)},\qquad
  \ket{u_c(\phi)}=\sum_{n_r\equiv c}\sqrt{b_r}\,e^{ir\phi}\ket{D_r^t},
\]
with $\lVert u_c\rVert^2=q_c$ and $\lvert\ip{u_c(\phi)}{u_c(\theta)}\rvert=\lvert a_c(\delta)\rvert$. The blocks
have orthogonal supports, so $\Delta$ is the sum of the distances within the blocks. Within a block,
let $\lVert u\rVert^2=\lVert v\rVert^2=q$. The operator $\proj u-\proj v$ has rank at most $2$, trace $0$,
and
\[
  \Tr\big(\proj u-\proj v\big)^2=2q^2-2\lvert\ip uv\rvert^2,
\]
so its eigenvalues are $\pm\sqrt{q^2-\lvert\ip uv\rvert^2}$, and half its \jarg{trace norm} is
$\sqrt{q^2-\lvert\ip uv\rvert^2}$. The \jarg{residue} measurement $Q_c=\sum_{n_r\equiv c}P_r$ commutes with both
states, so measuring it first loses nothing.
\end{proof}

Each block term is a sum of positive contributions from pairs of rungs, so the zero floor and the
\jarg{onset} can be read off directly.

\begin{corollary}[From \jarg{onset} onward]\label{cor:onward}
For every block,
\[
  q_c^2-\lvert a_c\rvert^2=4\sum_{\substack{r<s\\ n_r\equiv n_s\equiv c}}b_rb_s\sin^2\frac{(r-s)\delta}{2}.
\]
Consequently $\Delta=0$ for $t<d_0$, and at $t=d_0$
\[
  \Delta=2\,[p(1-p)]^{d_0/2}\Big\lvert\sin\frac{d_0\delta}{2}\Big\rvert ,
\]
which at $p=\tfrac12$ is the \jarg{onset} of Theorem~\ref{thm:threshold}(ii).
\end{corollary}
\begin{proof}
Expanding both terms over pairs of rungs in the block,
\[
  q_c^2-\lvert a_c\rvert^2=\sum_{r,s}b_rb_s\big(1-\cos(r-s)\delta\big)
  =\sum_{r\ne s}2b_rb_s\sin^2\frac{(r-s)\delta}{2},
\]
and pairing $(r,s)$ with $(s,r)$ gives the formula. For $t<d_0$ every block holds a single rung
(Lemma~\ref{lem:erasure}), so every term vanishes. At $t=d_0$ the block $c=0$ holds the rungs $0$ and
$d_0$, and contributes $2\sqrt{b_0b_{d_0}}\,\lvert\sin(d_0\delta/2)\rvert$ with
$b_0b_{d_0}=[p(1-p)]^{d_0}$; every other block still holds a single rung.
\end{proof}

At the other end, the leakage approaches one exponentially fast but never reaches it.

\begin{proposition}[Saturation]\label{prop:saturation}
We prove the following using the \jarg{Fuchs--van de Graaf} inequality~\cite{fuchsgraaf1999}. Perfect
distinguishability would require a polynomial with a single root to vanish at $d_0\ge2$ points, so it
never occurs. Precisely, if $d_0\ge2$ and $e^{id_0\phi}\ne e^{id_0\theta}$, then
\[
  1-d_0\,\gamma^t\le\Delta<1,\qquad
  \gamma=\max_{0\le q<d_0}\Big\lvert p+(1-p)\,e^{i(\delta+2\pi q/d_0)}\Big\rvert<1 .
\]
\end{proposition}
\begin{proof}
\emph{Upper bound.} Since $\sum_cq_c=1$, Theorem~\ref{thm:allt} gives $\Delta\le1$, with equality only if
$a_c(\delta)=0$ for every $c$. By Lemma~\ref{lem:erasure} the blocks are the classes
$r\equiv r_0\pmod{d_0}$, so $a_c=e^{ir_0\delta}A_{r_0}(z)$ with
\[
  A_{r_0}(z)=\sum_qb_{r_0+qd_0}\,z^q,\qquad z=e^{id_0\delta}.
\]
For every $x$ with $x^{d_0}=z$,
\[
  \sum_{r_0=0}^{d_0-1}x^{r_0}A_{r_0}(z)=\sum_rb_r\,x^r=\big(p+(1-p)x\big)^t .
\]
If every $A_{r_0}(z)$ vanished, this polynomial would vanish at all $d_0\ge2$ roots of $x^{d_0}=z$, but
its only zero is $x=-p/(1-p)$.

\emph{Lower bound.} By Lemma~\ref{lem:reduction}, in the relabelled \jarg{carriers}
\[
  \sigma_t(\phi)=\frac1{d_0}\sum_{a=0}^{d_0-1}\proj{\Psi_a},\qquad
  \ket{\Psi_a}=\big(\sqrt p\,\ket0+e^{i(\phi+2\pi a/d_0)}\sqrt{1-p}\,\ket1\big)^{\otimes t},
\]
and likewise $\sigma_t(\theta)$ with states $\ket{\Psi'_{a'}}$. Write $\sigma_t(\phi)=AA^\dagger$ with
$A=d_0^{-1/2}\sum_a\dyad{\Psi_a}{a}$, and $\sigma_t(\theta)=BB^\dagger$ in the same way. By the polar
decomposition, the \jarg{root fidelity} is
\[
  \sqrt F=\big\lVert\sqrt{AA^\dagger}\sqrt{BB^\dagger}\big\rVert_1=\lVert A^\dagger B\rVert_1
  \le\sum_{a,a'}\big\lvert(A^\dagger B)_{aa'}\big\rvert
  =\frac1{d_0}\sum_{a,a'}\big\lvert\ip{\Psi_a}{\Psi'_{a'}}\big\rvert\le d_0\,\gamma^t,
\]
since each overlap has modulus $\lvert p+(1-p)e^{i(\delta+2\pi(a-a')/d_0)}\rvert^t\le\gamma^t$. The
\jarg{Fuchs--van de Graaf} inequality gives $\Delta\ge1-\sqrt F$.

Finally, $\lvert p+(1-p)e^{i\alpha}\rvert=1$ only when $\alpha\in2\pi\Z$, and $\delta+2\pi q/d_0\in2\pi\Z$ for
some $q$ only when $e^{id_0\delta}=1$, which is excluded. Hence $\gamma<1$.
\end{proof}

\begin{figure}[t]
\centering
\includegraphics[width=0.82\textwidth]{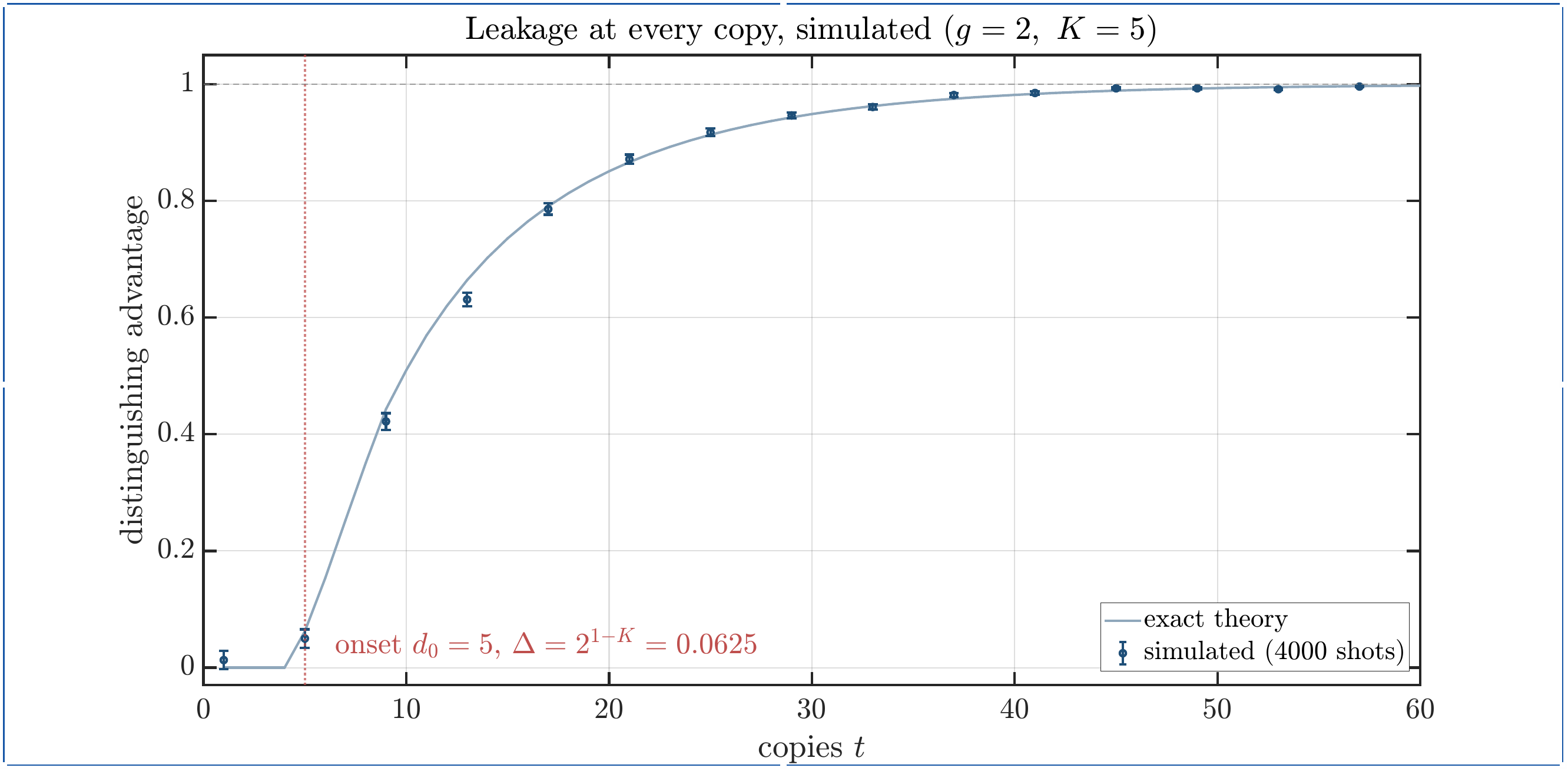}
\caption{Simulated leakage at every copy number, $g=2$, $K=5$. The Helstrom advantage from the sampled
optimal measurement ($4000$ shots; markers) follows the exact closed form of Theorem~\ref{thm:allt}
(solid line): zero through $t_{\max}=4$, a first leak $\Delta_{d_0}=2^{1-K}=0.0625$ at $t=d_0=5$ (dotted),
then an approach to $1$ that is never reached at finite $t$ (Proposition~\ref{prop:saturation}).}
\label{fig:leak}
\end{figure}

Figure~\ref{fig:leak} compares the closed form of Theorem~\ref{thm:allt} with a direct simulation:
the zero floor through $t_{\max}$, the faint \jarg{onset} at $t=d_0$, and the approach to one that is never
reached.

\subsection{Repetition and noise}

So far a single key protects a single batch of $t$ copies. In use, the sender transmits many batches,
either under the same key or under fresh keys, and the channel adds noise. This subsection treats
both.

\begin{proposition}[Repetition: one key or fresh keys]\label{prop:repeat}
We prove the following. The threshold counts all the copies sent under one key. Fresh keys for
batches below the threshold never accumulate leakage, and fresh keys at the \jarg{onset} leak only through
rare, \jarg{heralded} events. Let $N$ batches of $t$ copies each be sent.
\begin{enumerate}
  \item[(i)] \emph{One key for all batches.} The eavesdropper holds $\sigma_{Nt}(\phi)$, which leaks nothing
  exactly when $Nt\le t_{\max}$.
  \item[(ii)] \emph{A fresh key per batch, $t\le t_{\max}$.} The eavesdropper holds $\omega_t^{\otimes N}$ for
  every message.
  \item[(iii)] \emph{A fresh key per batch, $t=d_0\ge2$.} Write $\epsilon=2^{1-d_0}$ and
  $\kappa=\lvert\cos(d_0\delta/2)\rvert$. Then
  \[
    \Delta=\sum_{k=1}^{N}\binom Nk\epsilon^k(1-\epsilon)^{N-k}\sqrt{1-\kappa^{2k}}
    \ \le\ 1-(1-\epsilon)^N\ \le\ N\epsilon,
  \]
  with equality in the first bound exactly when $d_0\delta\equiv\pi\pmod{2\pi}$. Reaching an advantage
  $\Delta\ge A^\star$ therefore requires
  \[
    N\ \ge\ \frac{\ln\big(1/(1-A^\star)\big)}{\ln\big(1/(1-\epsilon)\big)}\ \ge\ \big(2^{d_0-1}-1\big)\ln\frac1{1-A^\star}
  \]
  batches, a number exponential in $d_0$.
\end{enumerate}
\end{proposition}
\begin{proof}
(i) Applying one key to $N$ batches is applying it to all $Ntg$ qubits,
$(V_a^{\otimes tg})^{\otimes N}=V_a^{\otimes Ntg}$, and the $N$ batches together are
$\ket{\psi_{g,\phi}}^{\otimes Nt}$. Theorem~\ref{thm:threshold} applies with $Nt$ copies.

(ii) Independent keys average independently, so the eavesdropper holds $\sigma_t(\phi)^{\otimes N}$, and
$\sigma_t(\phi)=\omega_t$ by Theorem~\ref{thm:threshold}(i).

(iii) At $t=d_0$, Lemma~\ref{lem:comb} gives a direct sum
\[
  \sigma_{d_0}(\phi)=(1-\epsilon)\,\rho_{\rm c}\ \oplus\ \epsilon\,\proj{\chi_\phi},\qquad
  \ket{\chi_\phi}=\tfrac1{\sqrt2}\big(\ket{0\cdots0}+e^{id_0\phi}\ket{1\cdots1}\big),
\]
where $\ket{\chi_\phi}$ is a \jarg{GHZ state} on all $d_0g$ qubits, whose \jarg{coherence} has \jarg{charge} $L$, and
$\rho_{\rm c}\propto\sum_{r=1}^{d_0-1}\binom{d_0}{r}\proj{D_r^{d_0}}$ does not depend on the message.
Expanding the $N$-fold tensor power, the term in which exactly the batches in a subset $S$ fall in the
second summand is
\[
  \epsilon^{\lvert S\rvert}(1-\epsilon)^{N-\lvert S\rvert}\,\proj{\chi_\phi}^{\otimes S}\otimes\rho_{\rm c}^{\otimes S^{c}} .
\]
Terms with different $S$ have orthogonal supports, and their weights do not depend on the message.
So $\Delta$ is the weighted sum of the distances between the \jarg{pure states} $\ket{\chi_\phi}^{\otimes k}$ and
$\ket{\chi_\theta}^{\otimes k}$, $k=\lvert S\rvert$, which are $\sqrt{1-\lvert\ip{\chi_\phi}{\chi_\theta}\rvert^{2k}}$ with
$\lvert\ip{\chi_\phi}{\chi_\theta}\rvert=\kappa$. Bounding each square root by $1$ gives $1-(1-\epsilon)^N$, with
equality exactly when $\kappa=0$, and \jarg{Bernoulli}'s inequality gives $N\epsilon$. Finally, solving
$1-(1-\epsilon)^N\ge A^\star$ for $N$ and using $-\ln(1-\epsilon)\le\epsilon/(1-\epsilon)=1/(2^{d_0-1}-1)$ gives
the bound on $N$.
\end{proof}

The decomposition in the proof says what the faint \jarg{onset} leak is.

\begin{corollary}[The \jarg{onset} leak is \jarg{heralded}]\label{cor:heralded}
At the \jarg{onset} the leak is a rare, clean event rather than a constant faint signal. Projecting an
intercepted batch onto $\mathrm{span}\{\ket{0\cdots0},\ket{1\cdots1}\}$ succeeds with probability
$\epsilon=2^{1-d_0}$, independent of the message, and then leaves the \jarg{pure state} $\ket{\chi_\phi}$; when it
fails, the batch is in the state $\rho_{\rm c}$ and carries no information. For the unbalanced message
of Definition~\ref{def:unbalanced} the same holds with
\[
  \epsilon=p^{d_0}+(1-p)^{d_0},\qquad
  \kappa=\frac{\big\lvert p^{d_0}+(1-p)^{d_0}e^{id_0\delta}\big\rvert}{\epsilon}
\]
in Proposition~\ref{prop:repeat}(iii).
\end{corollary}
\begin{proof}
For the balanced message this is the decomposition in the proof of Proposition~\ref{prop:repeat}(iii).
For the unbalanced message, the surviving block on $\{\ket{0\cdots0},\ket{1\cdots1}\}$ is $\proj w$ with
\[
  \ket w=\sqrt{p^{d_0}}\,\ket{0\cdots0}+e^{id_0\phi}\sqrt{(1-p)^{d_0}}\,\ket{1\cdots1},
\]
whose squared norm is $\epsilon=p^{d_0}+(1-p)^{d_0}$; the normalized overlap of two such states is
$\kappa$. Every other block holds a single rung with a weight that does not depend on the message, so
the subset expansion of Proposition~\ref{prop:repeat}(iii) goes through unchanged.
\end{proof}

The heralding explains why the repetition cost in Proposition~\ref{prop:repeat}(iii) scales as $1/\epsilon$, of the order
of $1/\Delta$ at the \jarg{onset}, and not as $1/\Delta^2$, as it would for a weak signal read against additive
noise. The numbers make the practical rule concrete: retire a key at the \jarg{onset} rather than keep using
it.

\begin{remark}[Key discipline: numerical values]\label{rem:discipline}
\begin{enumerate}
  \item[(a)] With $K=5$, $g$ coprime to $K$, and a fresh key per batch at the \jarg{onset}, an advantage of
  $\tfrac12$ on the best pair takes $N=11$ batches: Proposition~\ref{prop:repeat}(iii) with
  $\epsilon=\tfrac1{16}$ gives $N\ge\ln2/\ln(16/15)=10.74$.
  \item[(b)] With $K=5$, $g=2$ and one key for $t=10$ copies, Theorem~\ref{thm:allt} gives
  $\Delta_{10}=0.5099$ on the best pair.
  \item[(c)] For $g=1$ and $2\le K\le14$, the smallest $t$ at which the best pair reaches
  $\Delta\ge\tfrac12$ (Theorem~\ref{thm:allt}) is
  $t_{1/2}=2,4,7,10,15,20,25,32,39,47,56,66,76$ for $K=2,\dots,14$. A least-squares fit $t=cK^2$ gives
  $c=0.390$. This is an empirical fit, not a theorem.
\end{enumerate}
\end{remark}

Noise enters on both sides of the key. It can never help the eavesdropper, and \jarg{dephasing} hurts her
far more than it hurts the receiver.

\begin{proposition}[Noise cannot create leakage; \jarg{dephasing} suppresses the \jarg{onset}]\label{prop:noise}
Parts (i) and (ii) are the data-processing inequality for the \jarg{trace distance}, a consequence of
\jarg{Helstrom's theorem}~\cite{helstrom1969} (compare Lemma~\ref{lem:mono}), and we prove part (iii). Noise is a
channel and cannot add information, and \jarg{dephasing} hits the eavesdropper's $d_0$-\jarg{carrier} \jarg{coherence}
$d_0$ times but the receiver's single-\jarg{carrier} \jarg{coherence} only once.
\begin{enumerate}
  \item[(i)] For any channel $\mathcal N$ acting after the key,
  \[
    \Delta\big(\mathcal N\sigma_t(\phi),\mathcal N\sigma_t(\theta)\big)\le\Delta\big(\sigma_t(\phi),\sigma_t(\theta)\big).
  \]
  \item[(ii)] The same holds for noise acting before the key, provided it commutes with the key
  $V_a^{\otimes g}$ on each \jarg{carrier}.
  \item[(iii)] Under \jarg{dephasing} with strength $\eta$ on each \jarg{carrier} (Definition~\ref{def:dephasing}), at
  $t=d_0$ the eavesdropper's leak becomes
  \[
    \eta^{d_0}\,2^{1-d_0}\Big\lvert\sin\frac{d_0\delta}{2}\Big\rvert ,
  \]
  while the receiver, who holds the key, distinguishes two messages on a single \jarg{carrier} with
  $\eta\,\lvert\sin(\delta/2)\rvert$.
\end{enumerate}
\end{proposition}
\begin{proof}
(i) Let $E$ be the optimal measurement after $\mathcal N$. The \jarg{adjoint} $\mathcal N^\dagger$ of a channel is
positive and \jarg{unital}, so $0\le\mathcal N^\dagger(E)\le I$, and
\[
  \Tr\big[E\,\mathcal N(\rho-\sigma)\big]=\Tr\big[\mathcal N^\dagger(E)(\rho-\sigma)\big]\le\Delta(\rho,\sigma)
\]
by \jarg{Helstrom's theorem}. The same argument applies to $N$ batches.

(ii) If $\mathcal M\circ\mathrm{Ad}_{V_a^{\otimes g}}=\mathrm{Ad}_{V_a^{\otimes g}}\circ\mathcal M$ for every $a$, then
$\mathcal M^{\otimes t}$ commutes with the \jarg{twirl} $\mathcal T_t$, so the eavesdropper holds
$\mathcal M^{\otimes t}\big(\sigma_t(\phi)\big)$, and (i) applies.

(iii) \jarg{Dephasing} commutes with the key. On the $d_0$ \jarg{carriers}, consider a \jarg{coherence} between two
configurations $x,y\in\{\bar0,\bar1\}^{d_0}$ of the ends. Let $w(x)$ be the number of \jarg{carriers} of $x$ at
$\bar1$, and $h(x,y)$ the number of \jarg{carriers} at which $x$ and $y$ differ. The \jarg{coherence} carries the
phase $e^{i(w(x)-w(y))\phi}$, is multiplied by the \jarg{survival factor} $S\big(g(w(x)-w(y))\big)$ by the key
(Definition~\ref{def:key}), and by $\eta^{h(x,y)}$ by the \jarg{dephasing}. \jarg{Coherences} with $w(x)=w(y)$ carry
no $\phi$. The others survive only if $K\mid g(w(x)-w(y))$, that is, $d_0\mid w(x)-w(y)$, which leaves
only the pair $(0\cdots0,\,1\cdots1)$, with $h=d_0$ and amplitude $2^{-d_0}$. The difference of the two
states is therefore
\[
  \eta^{d_0}\,2^{-d_0}\Big[\big(e^{-id_0\phi}-e^{-id_0\theta}\big)\dyad{0\cdots0}{1\cdots1}+\hc\Big],
\]
and the computation in the proof of Theorem~\ref{thm:threshold}(ii) gives the stated leak. For the
receiver, two \jarg{dephased} single \jarg{carriers} differ by
$\tfrac\eta2\big[(e^{-i\phi}-e^{-i\theta})\dyad{\bar0}{\bar1}+\hc\big]$, whose \jarg{trace distance} is
$\eta\lvert\sin(\delta/2)\rvert$.
\end{proof}

\begin{corollary}[The two parties are not symmetric]\label{cor:asym}
The security margin widens as the channel degrades. The ratio of the largest leak to the
eavesdropper to the largest signal to the receiver is $(\eta/2)^{d_0-1}$.
\end{corollary}
\begin{proof}
Over all pairs of phases $\phi,\theta\in[0,2\pi)$, the largest value of each sine in Proposition~\ref{prop:noise}(iii) is $1$.
The ratio is then $\eta^{d_0}2^{1-d_0}/\eta=(\eta/2)^{d_0-1}$.
\end{proof}

\begin{figure}[t]
\centering
\includegraphics[width=\textwidth]{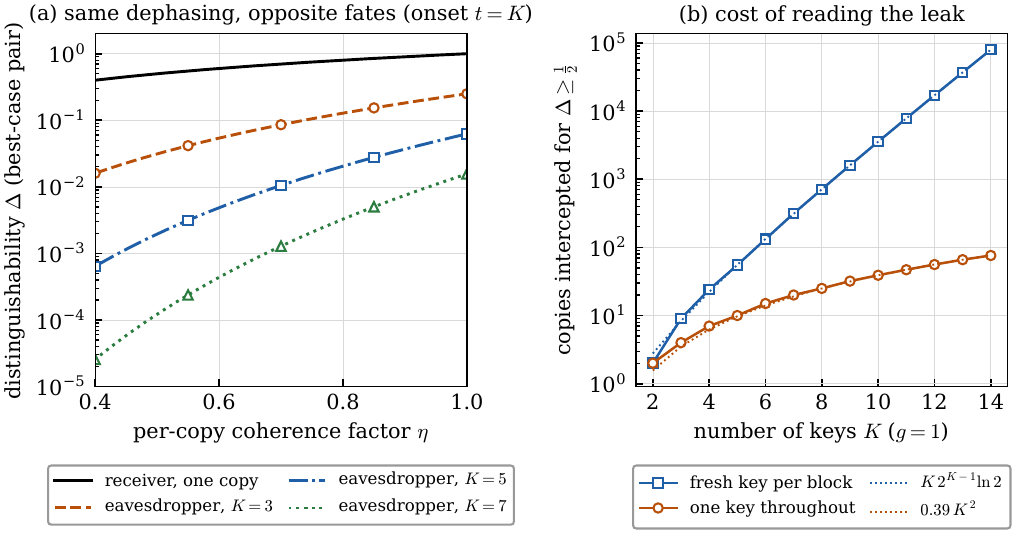}
\caption{Noise and repetition. (a)~\jarg{Dephasing} with \jarg{coherence} factor $\eta$ on each copy, $g=1$, each
party on its best pair: the keyed receiver's single-copy distinguishability $\eta$ (solid) against the
eavesdropper's \jarg{onset} leak $2^{1-K}\eta^K$ at $t=K$ (Proposition~\ref{prop:noise}(iii); broken lines).
Markers are computed from explicit key-averaged \jarg{density matrices} on $(\C^2)^{\otimes K}$. (b)~Copies of
one message that must be intercepted to reach advantage $\tfrac12$ on the best pair, $g=1$. With a
fresh key for each \jarg{onset} batch the count is $NK$, with $N$ from Proposition~\ref{prop:repeat}(iii),
growing as $K\,2^{K-1}\ln2$ (dotted). With one key throughout it is the smallest $t$ at which
Theorem~\ref{thm:allt} reaches $\tfrac12$, with the empirical fit $\approx0.39\,K^2$ (dotted) for
$2\le K\le14$.}
\label{fig:noise}
\end{figure}

Figure~\ref{fig:noise} shows both effects: the receiver's signal against the eavesdropper's \jarg{onset}
leak under the same \jarg{dephasing}, and the number of intercepted copies needed to read the leak under
the two key disciplines of Remark~\ref{rem:discipline}.

\subsection{Caveat: where the crib bites}

The guarantee of Theorem~\ref{thm:threshold} concerns the message alone, with every message on the
equator. Two departures break it: a known reference sent under the same key, and a message whose
amplitude depends on the secret.

\begin{proposition}[Known-reference (\jarg{crib}) leak]\label{prop:crib}
We prove the following. The mechanism is the known-phase-reference problem of \jarg{weak-coherent-pulse}
\jarg{QKD} (Lo and Preskill~\cite{lopreskill2007}) and of shared \jarg{reference frames} (Bartlett, Rudolph and
Spekkens~\cite{brs2004}): a known reference under the same key creates a \jarg{coherence} of zero \jarg{charge}
difference, which the key cannot touch. Suppose a known reference \jarg{carrier} $\ket{\psi_{g,0}}$ travels in
a second mode under the same key, and let $\Xi_\phi$ be the eavesdropper's joint state of message and
reference. With the relative observable
\[
  X_{\rm rel}=\dyad{\bar0\,\bar1}{\bar1\,\bar0}+\hc,
\]
\begin{enumerate}
  \item[(i)] $\Tr\big(X_{\rm rel}\,\Xi_\phi\big)=\tfrac12\cos\phi$;
  \item[(ii)] for $d_0\ge3$, $\Delta(\Xi_\phi,\Xi_\theta)=\tfrac12\lvert\sin(\delta/2)\rvert\le\tfrac12$, and for $d_0=2$,
  $\Delta(\Xi_\phi,\Xi_\theta)=\lvert\sin(\delta/2)\rvert$;
  \item[(iii)] independent keys on the two modes restore the hiding.
\end{enumerate}
\end{proposition}
\begin{proof}
With the message \jarg{carrier} first, the joint state before the key is
\[
  \tfrac12\big(\ket{\bar0\,\bar0}+\ket{\bar0\,\bar1}+e^{i\phi}\ket{\bar1\,\bar0}+e^{i\phi}\ket{\bar1\,\bar1}\big).
\]
A configuration with $w$ \jarg{carriers} at $\bar1$ has $gw$ ones, so the key multiplies it by $\zeta^{agw}$
(Definition~\ref{def:key}), and a \jarg{coherence} between configurations with $w$ and $w'$ \jarg{carriers} at $\bar1$
survives exactly when $K\mid g(w-w')$, that is, when $d_0\mid(w-w')$. The \jarg{coherences} that depend on
$\phi$ are, up to their conjugates, of three kinds. The \jarg{coherence}
$\tfrac14e^{-i\phi}\dyad{\bar0\,\bar1}{\bar1\,\bar0}$ has $w-w'=0$ and is always kept. The \jarg{coherence}
$\tfrac14e^{-i\phi}\dyad{\bar0\,\bar0}{\bar1\,\bar1}$ has $w-w'=2$ and is kept exactly when $d_0\le2$. The
\jarg{coherences} $\tfrac14e^{-i\phi}\dyad{\bar0\,\bar0}{\bar1\,\bar0}$ and $\tfrac14e^{-i\phi}\dyad{\bar0\,\bar1}{\bar1\,\bar1}$
have $w-w'=1$ and are kept only when $d_0=1$.
(i) Only the first contributes, giving $\Tr(X_{\rm rel}\Xi_\phi)=\tfrac14(e^{i\phi}+e^{-i\phi})=\tfrac12\cos\phi$.

(ii) For $d_0\ge3$ only the first \jarg{coherence} differs between the two messages, so $\Xi_\phi-\Xi_\theta$ has
rank two with eigenvalues $\pm\tfrac14\lvert e^{-i\phi}-e^{-i\theta}\rvert=\pm\tfrac12\lvert\sin(\delta/2)\rvert$. For
$d_0=2$ the second \jarg{coherence} adds an orthogonal block on $\{\ket{\bar0\,\bar0},\ket{\bar1\,\bar1}\}$ with
the same contribution.

(iii) With independent keys, each mode is averaged separately, and both kinds of surviving \jarg{coherence}
vanish.
\end{proof}

\begin{figure}[t]
\centering
\includegraphics[width=\textwidth]{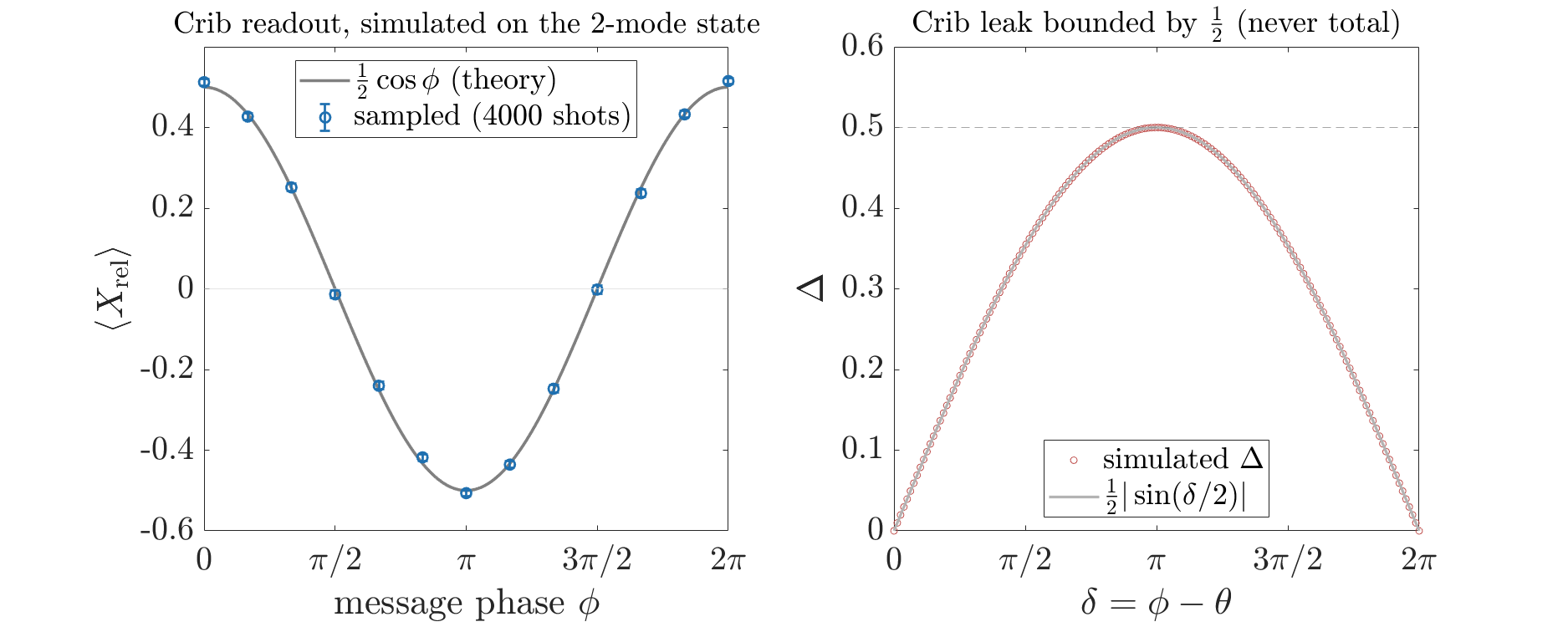}
\caption{Simulated \jarg{crib}. Left: the relative observable $X_{\rm rel}$ on the two-mode shared-key state,
sampled at $4000$ shots (markers), follows the readout $\tfrac12\cos\phi$ of
Proposition~\ref{prop:crib}(i) (solid line): the known reference turns the hidden phase into a measured
cosine. Right: the \jarg{trace distance} from the simulated states (circles) matches
$\tfrac12\lvert\sin(\delta/2)\rvert$ (solid line), bounded by $\tfrac12$ for one copy per mode and
$d_0\ge3$.}
\label{fig:crib}
\end{figure}

Figure~\ref{fig:crib} shows both parts of Proposition~\ref{prop:crib}, simulated on the joint
two-mode state: the cosine readout and the \jarg{trace distance} bounded by $\tfrac12$.

The second departure needs no reference at all. The key acts on phases only, so it cannot hide a
secret written into the amplitude.

\begin{proposition}[Amplitude caveat]\label{prop:tilt}
We prove the following. Populations have zero \jarg{charge} difference, so an amplitude that depends on
the message leaks at the first copy, whatever $K$ is. Let the message have \jarg{polar angle}
$\tfrac\pi2+\nu_\phi$,
\[
  \cos\Big(\frac\pi4+\frac{\nu_\phi}2\Big)\zb+\sin\Big(\frac\pi4+\frac{\nu_\phi}2\Big)e^{i\phi}\ob,
  \qquad \lvert\nu_\phi\rvert\le\nu .
\]
For every $K$ with $d_0\ge2$,
\[
  \Delta\big(\sigma_1(\phi),\sigma_1(\theta)\big)=\tfrac12\lvert\sin\nu_\phi-\sin\nu_\theta\rvert\le\nu ,
\]
and $\Delta\big(\sigma_t(\phi),\sigma_t(\theta)\big)\ge\tfrac12\lvert\sin\nu_\phi-\sin\nu_\theta\rvert$ for every $t\ge1$. An
amplitude that does not depend on the message ($\nu_\phi=\nu_\theta$) only rescales the \jarg{onset}, by
$[4p(1-p)]^{d_0/2}$, and keeps the threshold.
\end{proposition}
\begin{proof}
At $t=1$ with $d_0\ge2$, the \jarg{coherence} $\dyad{\bar0}{\bar1}$, of \jarg{charge} difference $g$, is removed by the
\jarg{twirl} (Lemma~\ref{lem:erasure}), so
\[
  \sigma_1(\phi)=p_\phi\proj{\bar0}+(1-p_\phi)\proj{\bar1},\qquad
  p_\phi=\cos^2\Big(\frac\pi4+\frac{\nu_\phi}2\Big)=\tfrac12\big(1-\sin\nu_\phi\big).
\]
For two diagonal states the \jarg{trace distance} is
$\lvert p_\phi-p_\theta\rvert=\tfrac12\lvert\sin\nu_\phi-\sin\nu_\theta\rvert\le\tfrac12(\lvert\nu_\phi\rvert+\lvert\nu_\theta\rvert)\le\nu$. For
larger $t$ the bound follows from Lemma~\ref{lem:mono}. For a fixed amplitude, the \jarg{onset} of
Corollary~\ref{cor:onward} divided by its value at $p=\tfrac12$ is $[4p(1-p)]^{d_0/2}$.

For example, $K=7$, $g=1$, $\nu_\phi=0.1$ and $\nu_\theta=-0.1$ give $\Delta=\sin0.1=0.0998$, which we
confirmed on explicit key-averaged states.
\end{proof}

A reference reused more than once under the same key makes the \jarg{crib} worse.

\begin{remark}[More copies under the shared key]\label{rem:morecrib}
Every additional copy under the shared key adds \jarg{coherences} of zero \jarg{charge} difference. For $K=7$ and
$g=1$, on the best pair of messages, one message copy with two reference copies gives $\Delta=0.7071$,
and two message copies with two reference copies give $\Delta=0.8536$. These values, computed from
explicit key-averaged \jarg{density matrices}, agree with $1/\sqrt2$ and $(2+\sqrt2)/4$ to four decimal
places; we have no closed form.
\end{remark}

\section{Demonstrations}\label{sec:demo}

The \jarg{onset} \jarg{coherence} of Theorem~\ref{thm:threshold} can be read with a single global basis change, and
its size fixes the number of shots needed to see it. We state both facts, then report the
measurements.

\begin{lemma}[Shallow \jarg{onset} observables]\label{lem:shallow}
We prove the following; the \jarg{GHZ states} involved are those of Greenberger, Horne and
Zeilinger~\cite{ghz1989}. The surviving \jarg{onset} \jarg{coherence} can be read with one global basis change,
without a \jarg{SWAP test}~\cite{buhrman2001}. Let $\sigma_x$ be the single-qubit flip and $\bar\sigma_x=\sigma_x^{\otimes g}$, which
exchanges the two ends of a \jarg{carrier}. On $\sigma_{d_0}(\phi)$:
\begin{enumerate}
  \item[(i)] the probability of finding all qubits at $0$ or all at $1$ is $2^{1-d_0}$;
  \item[(ii)] the parity $\bar\sigma_x^{\otimes d_0}$ has mean
  \[
    \big\langle\bar\sigma_x^{\otimes d_0}\big\rangle=2^{1-d_0}\cos d_0\phi
  \]
  for odd $d_0$, plus the constant $2^{-d_0}\binom{d_0}{d_0/2}$ for even $d_0$.
\end{enumerate}
In our demonstrations each \jarg{carrier} is a single qubit carrying the message phase, through the
relabelling of Lemma~\ref{lem:reduction}; there $\bar\sigma_x=\sigma_x$.
\end{lemma}
\begin{proof}
(i) By Lemma~\ref{lem:ladder}, the rungs $D_0$ and $D_{d_0}$ each have weight $2^{-d_0}$.

(ii) The operator $\bar\sigma_x^{\otimes d_0}$ exchanges $\bar0$ and $\bar1$ in every \jarg{carrier}, so
$\bar\sigma_x^{\otimes d_0}\ket{D_r^{d_0}}=\ket{D_{d_0-r}^{d_0}}$. At $t=d_0$ the only surviving \jarg{coherence} joins
rungs $0$ and $d_0$ (Lemma~\ref{lem:erasure}), and it contributes
$2^{-d_0}\big(e^{id_0\phi}+e^{-id_0\phi}\big)=2^{1-d_0}\cos d_0\phi$. A diagonal term $2^{-d_0}\binom{d_0}{r}P_r$
contributes $2^{-d_0}\binom{d_0}{r}\bra{D_r^{d_0}}\bar\sigma_x^{\otimes d_0}\ket{D_r^{d_0}}$, which is nonzero only for
$r=d_0-r$, that is, $r=d_0/2$.
\end{proof}

An exponentially faint signal needs exponentially many shots to be seen.

\begin{remark}[Detectability condition]\label{rem:detect}
Detecting the \jarg{onset} with the parity of Lemma~\ref{lem:shallow} takes $N\gtrsim4^{d_0-1}$ shots. The
parity has outcomes $\pm1$, so the mean of $N$ shots has \jarg{standard error} at most $N^{-1/2}$. Resolving
the amplitude $2^{1-d_0}$ at $z$ \jarg{standard errors} requires $2^{1-d_0}\ge zN^{-1/2}$, that is,
$N\ge z^2\,4^{d_0-1}$. The parity reads the \jarg{onset} as a faint signal against noise of order one, so its
cost scales as $1/\Delta^2$; the \jarg{heralded} attack of Corollary~\ref{cor:heralded} needs only of the order
of $1/\Delta$ repetitions.
\end{remark}

\paragraph{Measurements on IBM hardware.} We ran the demonstrations on an IBM Heron r2 processor
(\texttt{ibm\_fez}) on 18 November 2026, without \jarg{readout mitigation}, using about $5.5$ QPU-minutes.
The \jarg{noise floor} $f$ below is the $95$th percentile of the key-averaged \jarg{onset} \jarg{harmonic} under the
device's calibrated noise model; in theory this \jarg{harmonic} is identically zero below the threshold.

The \jarg{herald} probability of Lemma~\ref{lem:shallow}(i) was $0.250$, against the predicted $0.250$, and
the measured \jarg{GHZ coherence} followed $2^{1-d_0}\cos d_0\phi$ across the message phase with an RMS
residual of $0.029$. Under \jarg{dephasing} on each copy, the eavesdropper's \jarg{onset} signal and the keyed
receiver's single-copy signal scaled as $\eta^{2.64}$ and $\eta^{1.00}$, against the predicted
$\eta^{d_0}$ and $\eta^1$ (Proposition~\ref{prop:noise}(iii)).

At $K=3$ ($d_0=3$) the \jarg{onset} amplitude was $0.23$, about $28$ times the floor $f\approx0.008$. At
$K=5$ ($d_0=5$) the \jarg{herald} probability was $0.063$, against $2^{1-d_0}=0.0625$, and the \jarg{onset}
amplitude was $0.054\pm0.003$, about $7$ times the floor. For every $t<d_0$, at both $K=3$ and
$K=5$, the measured signal stayed within the floor, so the secure reuse window widened from two
copies at $K=3$ to four at $K=5$. Below the threshold the even-copy states showed the flip-invariant
\jarg{pedestals} $2^{-t}\binom{t}{t/2}$: $0.47$ against $\tfrac12$ at $t=2$, and $0.31$ against $\tfrac38$ at
$t=4$ ($K=5$).

\begin{figure}[t]
\centering
\includegraphics[width=\textwidth]{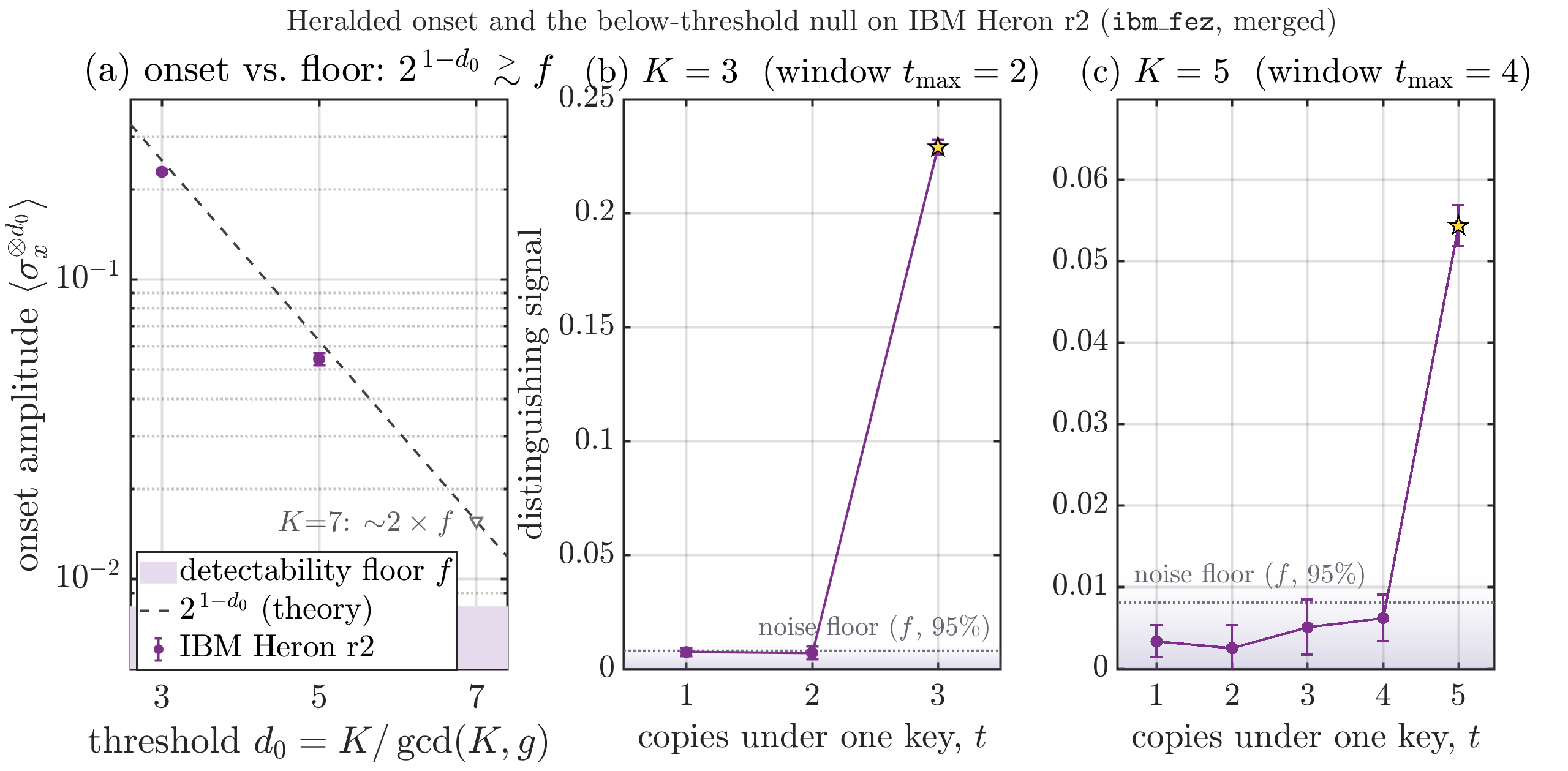}
\caption{\jarg{Heralded} \jarg{onset} and the null below the threshold on IBM Heron~r2 (\texttt{ibm\_fez}).
(a)~The \jarg{onset} amplitude $2^{1-d_0}$ (dashed) against the detectability floor $f$ (shaded; the $95$th
percentile of the key-averaged \jarg{onset} \jarg{harmonic} under the device noise model): the measured \jarg{onsets} at
$d_0=3$ and $5$ clear the floor by about $28$ and $7$ times, while a seven-key \jarg{onset} would clear it by
only about $2$ times, the first threshold whose resolution is limited by the number of shots.
(b,c)~The measured distinguishing signal against the number $t$ of copies under one key, for $K=3$
and $K=5$: zero in theory below the threshold, consistent with the floor at every $t<d_0$, and
clearing it only at the \jarg{onset} $t=d_0$ (star). The secure reuse window widens from two copies ($K=3$)
to four ($K=5$).}
\label{fig:hwhardware}
\end{figure}

\begin{figure}[t]
\centering
\includegraphics[width=\textwidth]{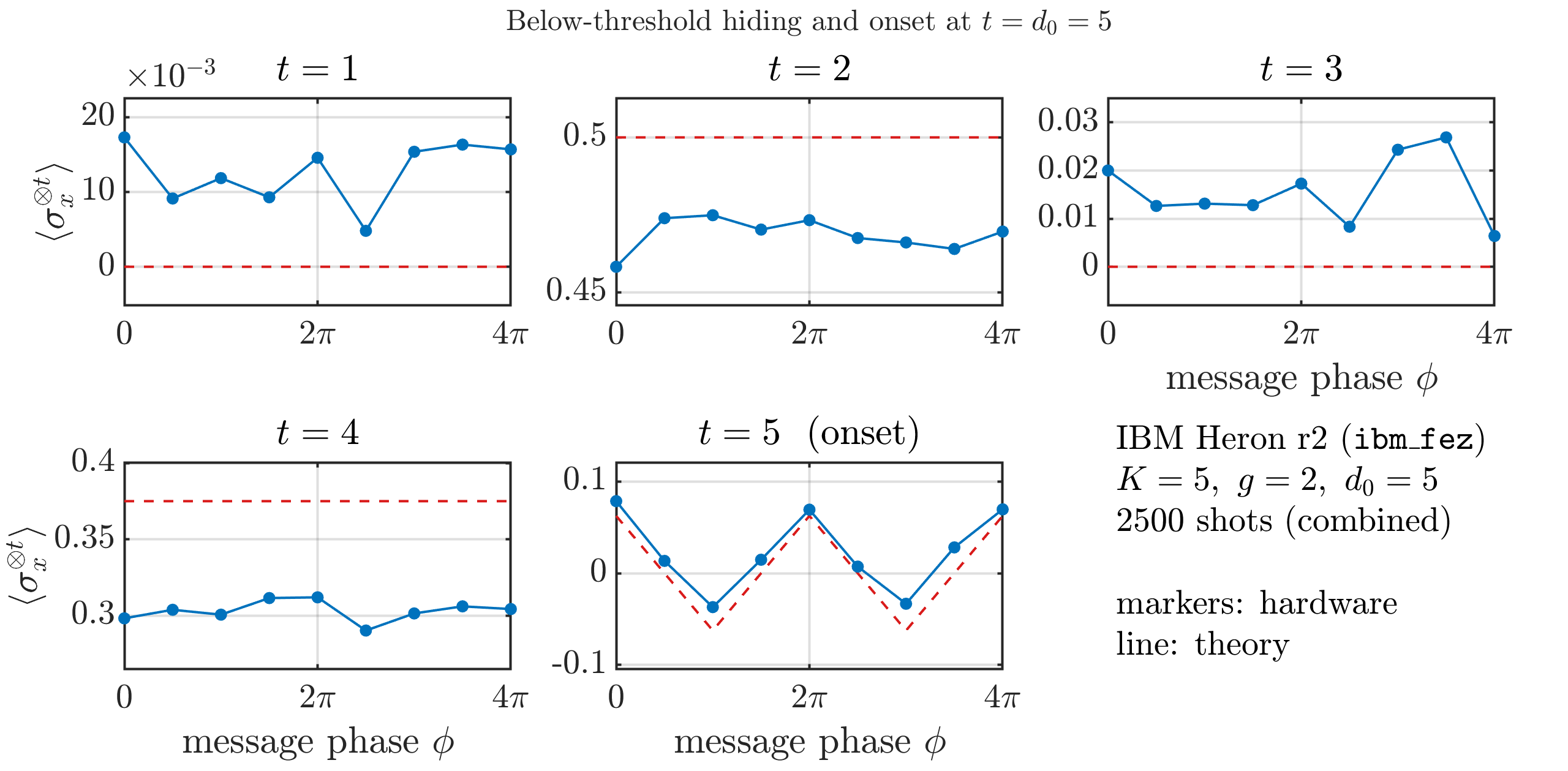}
\caption{Key-averaged $\langle\sigma_x^{\otimes t}\rangle$ against the message phase on \texttt{ibm\_fez},
$K=5$, $t=1,\dots,5$ ($2500$ shots per circuit, combined; markers hardware, line theory at the nine
sweep phases). Below the threshold the signal is flat, a null at $t=1,3$ and the flip-invariant
\jarg{pedestals} $2^{-t}\binom{t}{t/2}$ at $t=2,4$, and the dependence on $\phi$ appears only at the \jarg{onset}
$t=d_0=5$.}
\label{fig:hwsweeps}
\end{figure}

Figures~\ref{fig:hwhardware} and~\ref{fig:hwsweeps} show the hardware results.

\paragraph{IonQ noise model.} We also ran the same blocks under the IonQ \texttt{aria-2} noise model
(not the device) with 16{,}000 shots. The \jarg{herald} probability was $0.251$, and the \jarg{dephasing} exponents
were $2.99$ and $0.98$. The SWAP-test gap was consistent with zero for $t<d_0$ and rose to $0.048$ at
$t=d_0=3$, an $11.8\sigma$ departure from the floor. The ideal value of the gap is
$(2^{1-d_0})^2=0.0625$, the square of the leakage amplitude, so the gap certifies the \jarg{onset} but is not
the \jarg{trace distance} $\Delta$. With a fresh key per batch, the leak after $N=3$ batches was $0.58$
(Proposition~\ref{prop:repeat}(iii)), and below the threshold it was $0.007$.

\begin{figure}[t]
\centering
\includegraphics[width=\textwidth]{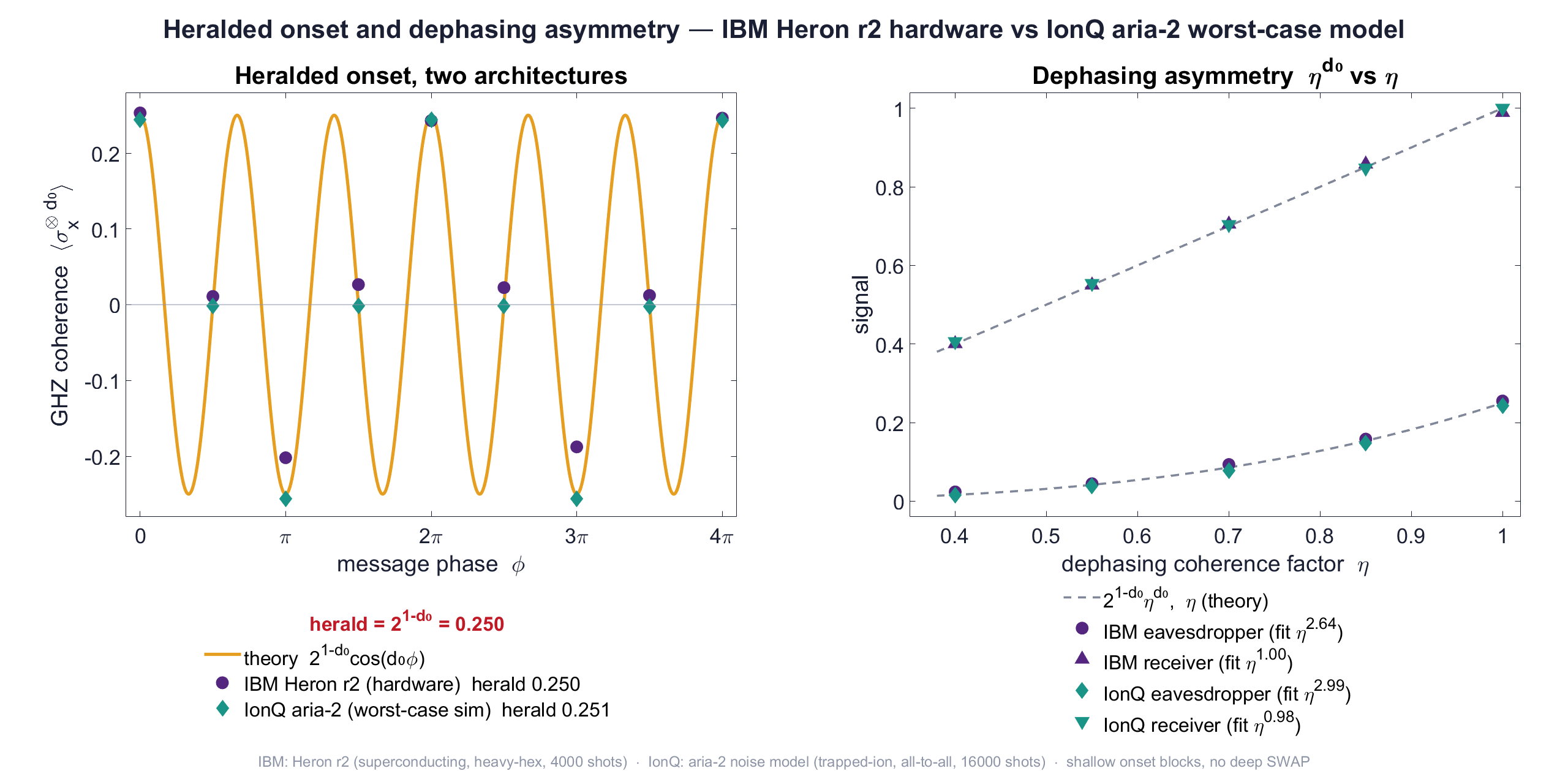}
\caption{\jarg{Heralded} \jarg{onset} and \jarg{dephasing} asymmetry on two architectures, $g=2$, $K=3$, $d_0=3$. Left: the \jarg{GHZ
coherence} $\langle\sigma_x^{\otimes d_0}\rangle$ measured on IBM Heron~r2 (hardware) and under the IonQ
\texttt{aria-2} noise model, both on $2^{1-d_0}\cos d_0\phi$, with \jarg{herald} probabilities $0.250$ and
$0.251\approx2^{1-d_0}$. Right: under \jarg{dephasing} $\eta$, the eavesdropper's \jarg{onset} signal, of order
$\eta^{d_0}$, against the receiver's, of order $\eta$, with fitted exponents $(2.64,1.00)$ on IBM and
$(2.99,0.98)$ on IonQ.}
\label{fig:twoarch}
\end{figure}

Figure~\ref{fig:twoarch} overlays the two architectures.

\section{Summary and discussion}\label{sec:discussion}

Reusing one key on $t$ identical copies turns privacy into an exact question of
\jarg{charge superselection}. The $t$ copies span \jarg{charges} up to $tg$, the key average keeps only
\jarg{charges} that are multiples of $K$, and privacy holds until a message \jarg{charge} first survives, at
$L=\lcm(K,g)$ (Figure~\ref{fig:lattice}). Below $d_0=K/\gcd(K,g)$ copies the states of all messages
coincide, so the hiding is \jarg{information-theoretic}, not merely small (Theorem~\ref{thm:threshold},
Corollary~\ref{cor:holevo}). The first surviving \jarg{charge} leaks $2^{1-d_0}\lvert\sin(d_0\delta/2)\rvert$,
exponentially faint, and Theorem~\ref{thm:allt} gives the leakage at every copy beyond, which
approaches one without reaching it (Proposition~\ref{prop:saturation}).

The cyclic key is the best phase key. Any phase key that hides $t$ copies needs at least $t+1$
settings and $\log_2(t+1)$ bits, and only the uniform regular polygon attains both
(Theorem~\ref{thm:phasekey}); among weightings of the cyclic settings, only a uniform effective key
reaches the threshold (Corollary~\ref{cor:uniform}). Even keys that entangle the copies with an
ancilla need at least $t+1$ labels (Theorem~\ref{thm:generalkey}). The restriction to phase messages
is what makes the key cheap: hiding every qubit state would need $(t+1)^2$ unitaries
(Proposition~\ref{prop:price}).

In use, the threshold counts all the copies sent under one key (Proposition~\ref{prop:repeat}). A
fresh key for every batch of at most $t_{\max}$ copies leaves any number of intercepted batches
independent of the message. A fresh key driven to the \jarg{onset} leaks only through a \jarg{heralded} \jarg{GHZ} event
of probability $2^{1-d_0}$ (Corollary~\ref{cor:heralded}), which takes of the order of $2^{d_0-1}$
batches to read, whereas one key reused past the threshold leaks quickly: for $g=1$ and
$2\le K\le14$, the number of copies needed for advantage $\tfrac12$ follows the empirical fit
$0.39\,K^2$ (Remark~\ref{rem:discipline}). Noise after the key, and noise before it that commutes with
the key, cannot create leakage, and \jarg{dephasing} suppresses the \jarg{onset} leak as $\eta^{d_0}$ while the keyed
receiver loses only a factor $\eta$ (Proposition~\ref{prop:noise}, Corollary~\ref{cor:asym}).

The guarantee has two precisely located edges. A known reference sent under the same key creates a
\jarg{coherence} of zero \jarg{charge} difference, which the key cannot touch (Proposition~\ref{prop:crib}), and a
secret written into the amplitude leaks at the first copy (Proposition~\ref{prop:tilt}). Both point to
the same hardening: independent keys for independent modes, pure-phase encoding, and retiring each
key after $t_{\max}$ copies. Without these measures the threshold is the wrong promise; with them it
is an exact one. The demonstrations of Section~\ref{sec:demo} observe the \jarg{heralded} \jarg{onset}, and the null
below the threshold, on a superconducting processor, with a trapped-ion worst-case noise model as a
stress test. Together, the results give the exact operating envelope for information-theoretically
secure key reuse on a quantum channel.

Open directions include \jarg{non-abelian key groups}, the composable (side-information) notion of
security, and the optimal key law past the threshold. Whether a key that is not a phase key can hide
$t$ copies with fewer than $\log_2(t+1)$ bits is open for $t\ge2$ (Theorem~\ref{thm:generalkey}). The
\jarg{onset} \jarg{GHZ coherence} is now measured on hardware (Section~\ref{sec:demo}); a full sweep below the
threshold on all-to-all hardware remains open.


\begin{thebibliography}{99}
\small
\bibitem{mosca2000} M.~Mosca, A.~Tapp, R.~de~Wolf, \emph{Private quantum channels and the cost of randomizing quantum information}, arXiv:quant-ph/0003101 (2000).
\bibitem{ambainis2000} A.~Ambainis, M.~Mosca, A.~Tapp, R.~de~Wolf, \emph{Private quantum channels}, Proc.\ 41st IEEE FOCS, 547--553 (2000).
\bibitem{boykin2003} P.~O.~Boykin, V.~Roychowdhury, \emph{Optimal encryption of quantum bits}, Phys.\ Rev.\ A \textbf{67}, 042317 (2003); arXiv:quant-ph/0003059 (2000).
\bibitem{leung2002} D.~W.~Leung, \emph{Quantum Vernam cipher}, Quantum Inf.\ Comput.\ \textbf{2}, 14--34 (2002).
\bibitem{boudaziman2007} J.~Bouda, M.~Ziman, \emph{Optimality of private quantum channels}, J.\ Phys.\ A \textbf{40}, 5415--5426 (2007).
\bibitem{leejeong2021} J.~Lee, K.~Jeong, \emph{High-dimensional private quantum channels and regular polytopes}, Commun.\ Phys.\ (Vietnam) \textbf{31}(2), 189--198 (2021); arXiv:2101.00230.
\bibitem{damgard2005} I.~Damg\r{a}rd, T.~B.~Pedersen, L.~Salvail, \emph{A quantum cipher with near optimal key-recycling}, CRYPTO 2005, LNCS \textbf{3621}, 494--510 (2005).
\bibitem{fehrsalvail2017} S.~Fehr, L.~Salvail, \emph{Quantum authentication and encryption with key recycling}, EUROCRYPT 2017, LNCS \textbf{10212}, 311--338 (2017).
\bibitem{bsz2020} J.~Bouda, M.~Sedl\'ak, M.~Ziman, \emph{Private quantum channels for multi-photon pulses and unitary $k$-designs}, arXiv:2009.06067 (2020).
\bibitem{cao2015} Z.~Cao, Z.~Zhang, H.-K.~Lo, X.~Ma, \emph{Discrete-phase-randomized coherent state source and its application in quantum key distribution}, New J.\ Phys.\ \textbf{17}, 053014 (2015).
\bibitem{boudabuzek2003} J.~Bouda, V.~Bu\v{z}ek, \emph{Security of the private quantum channel}, J.\ Mod.\ Opt.\ \textbf{50}, 1071--1077 (2003).
\bibitem{bgs2022} A.~Broadbent, C.~E.~Gonz\'alez-Guill\'en, C.~Schuknecht, \emph{Quantum private broadcasting}, Phys.\ Rev.\ A \textbf{105}, 022606 (2022).
\bibitem{helstrom1976} C.~W.~Helstrom, \emph{Quantum Detection and Estimation Theory} (Academic Press, 1976).
\bibitem{dicke1954} R.~H.~Dicke, \emph{Coherence in spontaneous radiation processes}, Phys.\ Rev.\ \textbf{93}, 99--110 (1954).
\bibitem{arecchi1972} F.~T.~Arecchi, E.~Courtens, R.~Gilmore, H.~Thomas, \emph{Atomic coherent states in quantum optics}, Phys.\ Rev.\ A \textbf{6}, 2211 (1972).
\bibitem{helstrom1969} C.~W.~Helstrom, \emph{Quantum detection and estimation theory}, J.\ Stat.\ Phys.\ \textbf{1}, 231--252 (1969).
\bibitem{holevo1973} A.~S.~Holevo, \emph{Bounds for the quantity of information transmitted by a quantum communication channel}, Probl.\ Peredachi Inf.\ \textbf{9}(3), 3--11 (1973) [Probl.\ Inf.\ Transm.\ \textbf{9}(3), 177--183 (1973)].
\bibitem{caratheodory1907} C.~Carath\'eodory, \emph{\"Uber den Variabilit\"atsbereich der Koeffizienten von Potenzreihen, die gegebene Werte nicht annehmen}, Math.\ Ann.\ \textbf{64}, 95--115 (1907).
\bibitem{caratheodory1911} C.~Carath\'eodory, \emph{\"Uber den Variabilit\"atsbereich der Fourier'schen Konstanten von positiven harmonischen Funktionen}, Rend.\ Circ.\ Mat.\ Palermo \textbf{32}, 193--217 (1911).
\bibitem{toeplitz1911} O.~Toeplitz, \emph{\"Uber die Fourier'sche Entwickelung positiver Funktionen}, Rend.\ Circ.\ Mat.\ Palermo \textbf{32}, 191--192 (1911).
\bibitem{jones1989} W.~B.~Jones, O.~Nj\aa stad, W.~J.~Thron, \emph{Moment theory, orthogonal polynomials, quadrature, and continued fractions associated with the unit circle}, Bull.\ London Math.\ Soc.\ \textbf{21}, 113--152 (1989).
\bibitem{trefethen2014} L.~N.~Trefethen, J.~A.~C.~Weideman, \emph{The exponentially convergent trapezoidal rule}, SIAM Rev.\ \textbf{56}, 385--458 (2014).
\bibitem{choi1975} M.-D.~Choi, \emph{Completely positive linear maps on complex matrices}, Linear Algebra Appl.\ \textbf{10}, 285--290 (1975).
\bibitem{dankert2009} C.~Dankert, R.~Cleve, J.~Emerson, E.~Livine, \emph{Exact and approximate unitary 2-designs and their application to fidelity estimation}, Phys.\ Rev.\ A \textbf{80}, 012304 (2009).
\bibitem{hayden2004} P.~Hayden, D.~Leung, P.~W.~Shor, A.~Winter, \emph{Randomizing quantum states: constructions and applications}, Commun.\ Math.\ Phys.\ \textbf{250}, 371--391 (2004).
\bibitem{ambainissmith2004} A.~Ambainis, A.~Smith, \emph{Small pseudo-random families of matrices: derandomizing approximate quantum encryption}, APPROX-RANDOM 2004, LNCS \textbf{3122}, 249--260 (2004).
\bibitem{fuchsgraaf1999} C.~A.~Fuchs, J.~van~de~Graaf, \emph{Cryptographic distinguishability measures for quantum-mechanical states}, IEEE Trans.\ Inf.\ Theory \textbf{45}, 1216--1227 (1999).
\bibitem{lopreskill2007} H.-K.~Lo, J.~Preskill, \emph{Security of quantum key distribution using weak coherent states with nonrandom phases}, Quantum Inf.\ Comput.\ \textbf{7}, 431--458 (2007).
\bibitem{brs2004} S.~D.~Bartlett, T.~Rudolph, R.~W.~Spekkens, \emph{Decoherence-full subsystems and the cryptographic power of a private shared reference frame}, Phys.\ Rev.\ A \textbf{70}, 032307 (2004).
\bibitem{ghz1989} D.~M.~Greenberger, M.~A.~Horne, A.~Zeilinger, \emph{Going beyond Bell's theorem}, in \emph{Bell's Theorem, Quantum Theory and Conceptions of the Universe}, ed.\ M.~Kafatos (Kluwer, 1989), 69--72.
\bibitem{buhrman2001} H.~Buhrman, R.~Cleve, J.~Watrous, R.~de~Wolf, \emph{Quantum fingerprinting}, Phys.\ Rev.\ Lett.\ \textbf{87}, 167902 (2001).
\end{thebibliography}
\end{document}